\documentclass[10pt]{article}

\usepackage{iftex}
\ifPDFTeX
  \pdfoutput=1
\fi
\usepackage{booktabs}

\usepackage[T1]{fontenc}
\usepackage{lmodern}
\usepackage{mathrsfs}
\usepackage{dsfont}
\usepackage{cancel}
\usepackage[usenames,dvipsnames]{xcolor}
\usepackage[setpagesize=false,pagebackref=false, 
linktocpage, bookmarksopen=true, colorlinks=true, 
linkcolor=db,citecolor=db,urlcolor=db]{hyperref}
\usepackage[parsep]{collref}	
\usepackage{amsmath, amssymb,amsthm}
\usepackage{booktabs,float,slashed}
\usepackage{appendix}
\usepackage{tikz} 
\usetikzlibrary{arrows,decorations.pathreplacing,decorations.markings,snakes}
\usetikzlibrary{cd}
\usepackage{tikz-feynman} 
\usepackage{xcolor}
\numberwithin{equation}{section}
\usepackage[dvipsnames]{xcolor}
\usepackage[framemethod=tikz]{mdframed}
\usepackage{mdframed}

\definecolor{llllb}{HTML}{ E7EFFF}
\definecolor{lllb}{HTML}{ B4CDFF}
\definecolor{llb}{HTML}{9ABCFF}
\definecolor{lb}{HTML}{679AFF}
\definecolor{b}{HTML}{4E89FF}
\definecolor{bb}{HTML}{1B67FF}
\definecolor{db}{HTML}{003CB4}
 \definecolor{ptl}{HTML}{2aadac }   
\definecolor{dg}{HTML}{298d7b}
\definecolor{ddg}{HTML}{1B7264}
\definecolor{lt}{HTML}{94D0C7}
\definecolor{llt}{HTML}{ECF7F5}
\definecolor{pp}{HTML}{6737F7}
\definecolor{lgr}{HTML}{dfebda}
\definecolor{lg}{HTML}{f8f8fa}
\definecolor{r}{HTML}{aa4444}

\newcommand{\al}[1]{\begin{align}{#1}\end{align}}

\usepackage[Euler]{upgreek}

\newcommand{\cG}{\mathcal G}

\numberwithin{equation}{section}

\def \qq{\mathrm q}

\newcommand{\la}[1]{\label{#1}}
\newcommand{\rf}[1]{(\ref{#1})}

\def \R {\mathrm R}

 \def\be{\begin{equation}}
 \def\ee{\end{equation}}
\def\ba{\begin{align}}
 \def\ea{\end{align}}

\def\bn{\begin{enumerate}}
\def\en{\end{enumerate}}
\def\bi{\begin{itemize}}
\def\ei{\end{itemize}}
\def\it{\item}

 \newcommand{\xref}[1]{\ifcsname r@#1\endcsname\ref{#1}\else\texttt{#1}\fi}

\newcommand{\vt}{\vartheta}

\newcommand{\cX}{\mathcal X}
\newcommand{\cZ}{\mathcal Z}

\numberwithin{equation}{section}
\newcommand{\cT}{\mathcal{T}}
\newcommand{\cR}{\mathcal{R}}
\newcommand{\cP}{\mathcal{P}}
\newcommand{\vk}{\varkappa}

\newcommand{\dd}{\mathrm{d}}
\newcommand{\eps}{\epsilon}
\newcommand{\J}{\mathcal J}

\newcommand{\tr}{\mathrm{tr}}

\def \U {U}
 \def \q{X^2}

\usepackage{datetime}

\title{M2 in AdS$_4$}
\begin{document}
\begin{titlepage}

\hfill{\small Imperial-TP-2026-ZW-01}

\vspace{1cm}

\begin{center}
{\LARGE
M2-brane $S^3/\mathbb Z_k$ instantons
in mass deformed ABJM 
\par}
  
  \vspace{1.5cm}
  
  {\large 
    Zihan Wang\footnote{zihan.wang18@imperial.ac.uk}
  \par}
  
  \vspace{0.6em}
  
  {\it \small  Abdus Salam Centre for Theoretical Physics \\
  
  Imperial College London, SW7 2AZ, UK \par}
\end{center}

\vspace{1cm}

\begin{abstract}

\noindent We study Euclidean M2-brane instantons wrapping
$S^3/\mathbb Z_k$ in the deformed eleven-dimensional background dual to ABJM theory with a
one-parameter mass deformation. The deformation lifts the zero modes that were present in the undeformed background. 
Its classical action and one-loop determinant reproduce one of the two diagonal world-sheet instanton sectors of the non-perturbative part of the mass-deformed grand potential.  For the remaining mixed world-sheet instanton sector, we propose possible M2-brane embeddings.  We expand the M2-brane action near one of the diagonal world-sheet instanton saddles to quartic order in bosonic and
fermionic fluctuations, and compute the two-loop correction to the free energy for $k>2$ with deformation parameter $\vk \in(0,1)$. The bosonic-, fermionic-, and mixed-vertex
contributions to the free energy cancel for all values of $\vk$, which provides further evidence in support of the M2-ensemble  proposal where the instanton
contribution is conjectured to be one-loop exact.

\end{abstract}
\end{titlepage}

\tableofcontents

\section{Introduction}
\label{sec:introduction}

Supersymmetric localization provides opportunities to probe
non-perturbative effects in M-theory. A well-controlled setting is the $U(N)_k\times U(N)_{-k}$ ABJM theory \cite{Aharony:2008ug},
whose large-$N$ expansion at fixed Chern-Simons level $k$ is dual to
M-theory on $\mathrm{AdS}_4\times S^7/\mathbb Z_k$. 
The localized $S^3$ partition function contains a perturbative $1/N $ expansion resumming into an Airy function \cite{Drukker:2010nc,  Herzog:2010hf,Fuji:2011km, Marino:2011eh}.
Analogous Airy structures are also observed in mass- and squashing-deformed ABJM theories \cite{Nosaka:2016vqf,Hatsuda:2016uqa,Chester:2021gdw,Bobev:2022eus,Bobev:2025ltz,Kubo:2024qhq}.  The perturbative grand-canonical potential takes a cubic form \cite{Gautason:2025plx}, with various coefficients reproduced from higher-derivative and quantum-supergravity computations \cite{Bergman:2009zh,Bhattacharyya:2012ye,Bobev:2020egg,Hristov:2022lcw,BenettiGenolini:2026kjy,BenettiGenolini:2026cyc}.

The localized $S^3$ partition function admits a Fermi-gas representation \cite{Marino:2011eh}  in which
the perturbative Airy-function behavior is supplemented by
exponentially suppressed non-perturbative corrections \cite{Drukker:2011zy,Hatsuda:2012dt,Hatsuda:2013gj,Calvo:2012du,Hatsuda:2013oxa,Hatsuda:2015gca,Grassi:2014zfa}. These are 
organized in the grand-canonical ensemble as worldsheet-, membrane- and bound-state instanton sectors. In type IIA language, there are  worldsheet instantons wrapping $\mathbb{CP}^1\subset\mathbb{CP}^3$~\cite{Cagnazzo:2009zh,Drukker:2011zy} and  Euclidean D2-branes wrapping $\mathbb {RP}^3$ \cite{Drukker:2011zy}. In M-theory, both lift to Euclidean M2-branes wrapping different three-cycles of $S^7/\mathbb{Z}_k$~\cite{Becker:1995kb,Harvey:1999as,Drukker:2011zy}.

The instanton coefficients can be determined exactly or
with high numerical precision on the field-theory side. Deriving them
directly from the semiclassical M2-brane path integral 
requires quantizing the M2-brane \cite{Bergshoeff:1987cm} beyond the classical level. The world-volume theory is not renormalizable. Nevertheless, its one-loop partition function is finite and has been matched to localisation in a growing list of examples:
\cite{Giombi:2023vzu,  Beccaria:2025vdj, Beccaria:2023ujc, Drukker:2020swu,Beccaria:2023sph,Kurlyand:2026yke,Kurlyand:2026gxi,Tseytlin:2026rxv}. 
Recent works \cite{BenettiGenolini:2026gjn,Hristov:2026avm,BenettiGenolini:2026ojt} have also developed an equivariant treatment of the M-theory path integral, in which membrane actions and one-loop determinants are obtained using equivariant localisation, including for the instanton sector of mass- and squashing-deformed theories. This paper focuses on fluctuation analysis around an instanton in the mass-deformed background.

A subtlety in this comparison for the $S^3/\mathbb Z_k$ instanton is the presence of bosonic and fermionic zero modes. In the type-IIA description, the $\mathbb{CP}^1$ instanton contains twelve bosonic and twelve fermionic zero modes. In \cite{Gautason:2023igo}, these modes were regulated by introducing a supersymmetric mass deformation of ABJM theory and subsequently taking the undeformed limit. In the eleven-dimensional description, the corresponding $S^3/\mathbb Z_k$ membrane exhibits the uplift of the same degeneracy. Its treatment requires a collective-coordinate prescription \cite{Tseytlin:2026dhy} or alternatively a mass deformation. Understanding this mechanism at the level of the M2-brane worldvolume is one of the motivations for the present work.

Beyond one loop, two-loop corrections have recently been computed for the $\mathrm{AdS}_3$ brane in $\mathrm{AdS}_7\times S^4$ \cite{Beccaria:2025ahf}, for the $\mathrm{AdS}_2\times S^1$ brane dual to the ABJM Wilson loop \cite{Beccaria:2026zjj},  for membrane flat background in \cite{Tseytlin:2026ctl} and for the $S^3/\mathbb{Z}_k$ instanton itself \cite{Tseytlin:2026dhy}. In the second and fourth  cases, the two-loop term vanishes. The vanishing of these corrections is relevant to the question of which ensemble naturally describes the semiclassical M2-brane partition function.
As proposed in \cite{Gautason:2025per,Gautason:2025plx,Bobev:2026gir,vanMuiden:2026nsp}, fixing the
appropriate M-theory background fields  relates the worldvolume path integral to a grand-canonical field-theory observable rather than  to the canonical partition function at fixed rank $N$.  The canonical and grand-canonical interpretations agree at the classical and one-loop orders but
generally make different predictions starting at two loops.

In this paper we study probe M2-branes in a one-parameter
mass-deformed ABJM background\footnote{More general supersymmetric mass deformations of ABJM
theory on $S^3$ are described by solutions of four-dimensional gauged supergravity; see, for example, \cite{Freedman:2013oja}. The background used here is the one-parameter $SO(4)\times SO(4)$-invariant uplift  in \cite{Gautason:2023igo}. For two independent mass parameters, the enhanced symmetry is generically reduced, and the eleven-dimensional fields and M2-brane fluctuation operators appropriate to the corresponding saddles require a separate analysis. }, in which the world-volume zero modes that occur in the undeformed background are lifted. 
For $k=1,2$, the deformation can be embedded as an $SO(4)\times SO(4)\subset SO(8)$ deformation. For $k>2$, the global symmetry is reduced by the $\mathbb Z_k$ quotient, and we use the continuation of the $SO(4)\times SO(4)$ ansatz defined on the $S^7$ covering space. A mass-deformed matrix model was analysed in \cite{Nosaka:2024gle} using its Fermi-gas representation and bilinear relations among grand partition functions. Its grand potential contains four signed worldsheet-instanton weights with dependence on the mass parameters. We briefly review these gauge-theory results below.

\def \N {\mathrm N}
The $U(N)_k\times U(N)_{-k}$ ABJM theory in three-dimensional $\mathcal N=2$ notation has matter sector containing two bifundamental chiral multiplets $Z^a$, $a=1,2$, transforming in $(\bar{N},N)$, and two chiral multiplets $W_b$, $b=1,2$, transforming in $(N,\bar N)$. At the superconformal point, the four chiral multiplets have equal R-charges,
$\Delta_{Z^a}=\Delta_{W_b}=\frac12$. The one-parameter mass-deformation is associated with a $U(1)$ subgroup of the $SU(4)_R$ symmetry; it assigns the R-charges as \cite{Nosaka:2024gle,Freedman:2013oja}
\be
\Delta_{Z^1}=\Delta_{Z^2}=\frac {1+\varkappa}2\ ,\qquad \Delta_{W_1}=\Delta_{W_2}=\frac {1-\varkappa}2 \ ,\qquad\qquad  |\varkappa|<1\ ,\la{2111}
\ee
where $\varkappa$ denotes the mass-deformation parameter\footnote{$\varkappa$ is related to an imaginary continuation of the mass parameters used in \cite{Nosaka:2024gle}: 
$\pi \varkappa =im_1=-im_2$. For real $\varkappa$,  the mass parameters $m_1,m_2$ are purely imaginary, and the resulting real R-charge shifts can be viewed as an analytic continuation of the $\mathcal N=2$ preserving real-mass deformation, as described in \cite{Closset:2012vg,Freedman:2013oja}.
}. The supersymmetric localisation formula \cite{Hama:2011ea} gives the following $S^3$ partition function for mass-deformed ABJM theory:
\al{
& Z_{k}\left(N;\varkappa\right)=\frac{1}{(N!)^2} \int \frac{d^N x}{(2 \pi)^N} \frac{d^{N} y}{(2 \pi)^{N}} e^{\frac{i k}{4 \pi}\sum_{i=1}^N (x_i^2- y_i^2)} \frac{\prod_{i<j}^N\left(2 \sinh \frac{x_i-x_j}{2}\right)^2 \prod_{i<j}^{N}\left(2 \sinh \frac{y_i-y_j}{2}\right)^2}{\prod_{i,j=1}^N \left(2 \cosh \frac{x_i-y_j+i\pi \varkappa}{2}\right)\left(2 \cosh \frac{y_i-x_j-i\pi \varkappa}{2}\right)}\la{21}\ ,
}
This partition function is studied using the Fermi-gas representation and
bilinear relations of the grand partition functions in
\cite{Nosaka:2024gle}, providing recursion equations in the rank $N$ and allowing the
partition function to be evaluated at large but finite $N$. The result is written in terms of the grand partition function
\be
\Xi_{k}(\mu;\varkappa )=\sum_{N=0}^\infty e^{\mu N} Z_{k}(N;\varkappa)=\sum_{n \in \mathbb Z } e^{J_k(\mu+2 \pi i n)}\ ,
\ee
where $J_k(\mu)$ is the modified grand canonical potential, containing perturbative $J_k^{\rm p}(\mu)$ and non-perturbative $J_k^{\rm {np}}(\mu)$ parts 
\be
J_k(\mu;\varkappa)=J_k^{\rm pert}(\mu;\varkappa)+J_k^{\rm np}(\mu;\varkappa)\ ,\qquad
J_k^{\rm pert}=\frac{C}{3}\mu^3+B\mu+A\ .
\la{2.4}
\ee
The perturbative  coefficients $C,B,$ and $A$ are
\al{
C(\varkappa)&=
\frac{2}{\pi^2k(1-\varkappa^2)^2}\ ,\qquad \qquad\quad  B(\varkappa)=\frac{k}{24}+\frac{1+\varkappa^2}{3k(1-\varkappa^2)^2}\ ,\\
A(\varkappa)&=\frac12\left[A_{\rm ABJM}\big(k(1+\varkappa)\big)+A_{\rm ABJM}\big(k(1-\varkappa)\big)\right].
\la{25}
}
 $A_{\rm ABJM}(k)$ is the constant-map function of the
undeformed ABJM matrix model.
The nonperturbative grand potential $J_k^{\rm np}(\mu;\varkappa)$ sums over instanton configurations. It  
contains worldsheet- and
membrane-instanton sectors $J_k^{\rm ws}(\mu;\varkappa)$ and $J_k^{\rm mb}(\mu;\varkappa)$:
\be
J_k^{\rm np}(\mu;\varkappa)=J_k^{\rm ws}(\mu;\varkappa)+J_k^{\rm mb}(\mu;\varkappa)+\text{bound states}.
\ee
In the type-IIA description, these are fundamental strings
wrapping $\mathbb{CP}^1$  studied in \cite{Gautason:2023igo} and Euclidean D2-branes wrapping
$\mathbb{RP}^3$. Both of these have an eleven-dimensional
description in terms of wrapped M2-branes. 
The $\mathbb{RP}^3$ M2 sector is subleading; see also \cite{Beccaria:2023ujc} for undeformed ABJM. 
In this paper, we look at 
the worldsheet sector, 
with one-instanton contribution to the modified grand potential written as \cite{Drukker:2011zy,Hatsuda:2015gca}\footnote{The instanton exponents and their one-instanton coefficients for the mass-deformed case were inferred in \cite{Nosaka:2024gle} from the bilinear relations and high-precision finite-rank data.} 
\al{
J_{k,1}^{\rm ws}(\mu;\varkappa)=\sum_{\tau_1,\tau_2=\pm 1}\gamma_{\tau_1,\tau_2}e^{-\mu \omega_{\tau_1,\tau_2}}\ ,\qquad \la{28}
}
where the instanton coefficients $\gamma_{\tau_1,\tau_2}$ and exponents $\omega_{\tau_1,\tau_2}$ are \cite{Nosaka:2024gle}
\be
\omega_{\tau_1,\tau_2}=\frac{4}{k(1+\tau_1\varkappa)(1+\tau_2 \varkappa)}\ ,\qquad \gamma_{\tau_1,\tau_2}^{-1}= {4\sin\!\left[\frac{2\pi}{k(1+\tau_1\varkappa)}\right] \sin\!\left[\frac{2\pi}{k(1+\tau_2\varkappa)}\right]}\la{29}\ .
\ee
There are four worldsheet  sectors: two diagonal sectors $(\tau_1,\tau_2)\in \{(+,+),(-,-)\}$ and two mixed sectors $(\tau_1,\tau_2)\in \{(+,-),(-,+)\}$. In the undeformed limit,
the four sectors recombine into
\be
J_{k,1}^{\rm ws}(\mu;0)=\frac{e^{-4\mu/k}}{\sin^2(2\pi/k)}\ ,\la{211}
\ee
for which the membrane interpretation is discussed in \cite{Gautason:2023igo,Beccaria:2023ujc,Tseytlin:2026dhy}. We will focus on the diagonal $(+,+)$ sector in the deformed theory in this paper. 

An inverse Laplace transform relates the grand canonical partition function to the fixed-$N$ canonical partition function
\al{
Z_{k}(N)
&=\int_{c-i \infty}^{c+i\infty} \frac{d \mu}{2 \pi i} e^{J^{\rm pert}_k(\mu)-\mu N}\big(1+\sum_{\tau_1,\tau_2=\pm 1}\gamma_{\tau_1,\tau_2}e^{-\mu\omega_{\tau_1,\tau_2}}+...\big)=Z^{\mathrm p}_{k}(N)Z^{\mathrm{np}}_{k}(N)\ ,
}
where the perturbative and non-perturbative contributions are written as
\al{&
Z^{\mathrm{p}}_{k}(N)=e^A C^{-\frac 13}\mathrm{Ai}\big[C^{-\frac13}(N-B)\big]\ ,\ \ \,\\
&
Z^{\mathrm{np}} _k(N)=1+\sum_{\tau_1,\tau_2=\pm 1}\gamma_{\tau_1,\tau_2}\frac{\mathrm{Ai}\big[C^{-\frac13}(N-B+\omega_{\tau_1,\tau_2 })\big]}{\mathrm{Ai}\big[C^{-\frac13}(N-B)\big]}+... \ .\
}
The one-instanton correction to the free energy from the non-perturbative part of the partition function is 
\al{
F_{k}^{\mathrm{inst}}&=-\log Z^{\mathrm{np}}_{k}
=-\sum_{\tau_1,\tau_2=\pm 1}\gamma_{\tau_1,\tau_2}\,\exp\Big[{-2 \pi \sqrt{\frac{2 N}{k}} \frac{1-\tau_1 \varkappa}{1+\tau_2 \varkappa}}\Big]\left(1+\frac{h_{\tau_1,\tau_2}(k, \varkappa)}{\sqrt{N}}+O\left(N^{-1}\right)\right) ,\la{2214}
}
where $h_{\tau_1,\tau_2}$ is non-vanishing for general values of $k$ and $\vk$
\al{
h_{\tau_1,\tau_2}=\frac{\pi}{\sqrt{2 k}} \frac{1-\varkappa^2}{D_{\tau_1,\tau_2}}\left[\frac{k}{12}+\frac{2\left(1+\varkappa^2\right)}{3 k\left(1-\varkappa^2\right)^2}-\frac{4}{k D_{\tau_1,\tau_2}}\right]\ ,\qquad D_{\tau_1,\tau_2}=(1+\tau_1 \varkappa)(1+\tau_2\varkappa)\ .
}
In the modified grand potential interpretation, the comparison to M2 partition function is through 
\be 
J^{\rm np}_k(\mu)\equiv \mathcal Z^{\rm inst}_{\rm M2}(k,\mu) \ ,
\ee
 the one-instanton M-theory contribution is proportional to $e^{-\mu\omega_{\tau_1,\tau_2}}$ with no inverse powers of $\mu$ terms. After the inverse Laplace transform, in the fixed-N partition function interpretation
 \be
 F^{\rm inst}_k(N)=-\mathcal Z_{\rm M2}^{\rm inst}(k,N)\ .
 \ee
Its large-$N$ expansion generates the prefactor and the $N^{-1/2}$ correction in \rf{2214}. The two ensembles predict the same leading instanton action but organise quantum corrections at the order $N^{-1/2}$ differently\footnote{At two-loop in expansion in inverse tension, there are correction terms from the Bergman-Hirano shift \cite{Bergman:2009zh}.
In the $\mu$-ensemble, it amounts to a shift in the definition of $\mu_*$, while for the fixed-N interpretation, the two-loop terms are shifted. 
 For an undeformed background, this is to write the expression for free energy in terms of $k$ and $\lambda$. While keeping $k$ fixed, $\lambda$ is shifted to $\lambda\to \lambda-\frac 1{24}(1-\frac1{k^2})$. For leading planar terms, both interpretations agree after taking into account the Bergman-Hirano shift. The difference first appear in the non-planar terms.
}. A two-loop computation on the instanton world volume would provide a valuable test for both interpretations.

We consider an isolated supersymmetric M2-brane saddle whose
classical action corresponds to the $(+,+)$ diagonal instanton sector.
The membrane wraps $S^3/\mathbb Z_k$, while the mass deformation
modifies its transverse fluctuation masses through the warped metric
and four-form flux. The deformation
lifts all bosonic and fermionic zero modes for
$\varkappa\in(0,1)$. The resulting Gaussian integral is 
described by ordinary determinants. The result for both the exponential weight and
the prefactor agrees with the corresponding terms in the mass-deformed grand
potential \rf{29} of \cite{Nosaka:2024gle}. 

The $(-,-)$ saddle involves zero- and negative-modes, which we do not analyze independently. We infer its classical action and instanton coefficient from the $(+,+)$ result by applying a discrete symmetry transformation.
This inference should be understood as applying to the appropriately regulated fluctuation expressions; a direct treatment of the $(-,-)$ zero- and negative-modes is left for future work.


We then expand the gauge-fixed M2-brane action to quartic order near the $(+,+)$ saddle in  terms of the
bosonic and fermionic fluctuations to evaluate the two-loop
correction to the free energy for $k>2$. The purely bosonic, purely fermionic and mixed
boson--fermion diagrams are individually non-vanishing and depend
non-trivially on the deformation. Nevertheless, their sum   gives a vanishing two-loop result   throughout
the open interval $\varkappa\in(0,1)$, giving evidence in support of  the
grand-canonical interpretation of the M2-brane path integral. 

This paper is organised as follows. In section \ref{sec:sum} we introduce the set-up 
mass-deformed supergravity background and M2 embedding, followed by a summary of results.
In section \ref{sec:M2} we introduce the M2-brane probe in the
mass-deformed background, evaluate the classical action of the wrapped $S^3/\mathbb Z_k$ embedding, and
derive the quadratic fluctuation operators. We compute the one-loop
determinant and compare the resulting instanton weight with the localisation result. 

In section
\ref{sec:green} we collect the coincident bosonic and fermionic Green's functions on $S^3/\mathbb Z_k$,
including their first and second derivatives. For $\varkappa\in(0,1)$ the deformation lifts the zero modes of the
undeformed background, and the fermionic functions can be expressed
through the bosonic ones. In section \ref{sec:2loop} we expand the action to quartic order in the
fluctuations and evaluate the two-loop correction. The bosonic, mixed and purely fermionic
contributions are computed separately, and we find that their sum vanishes for all values of the
deformation parameter. 

Appendix \ref{s:wv} contains the convention for world-volume coordinates and the frames. The quartic bosonic and fermionic actions are
derived in appendices \ref{app:B} and \ref{app:C}. Appendices \ref{app:D} and \ref{app:E} give the
derivation of the bosonic and fermionic Green's functions in terms of Wigner functions. In appendix
\ref{app:F}, we discuss a candidate embedding for the mixed instanton sectors.

\section{Set up and summary}
\la{sec:sum}

The mass-deformation of ABJM is described holographically by a
supersymmetric deformation of the eleven-dimensional background. 
Let us use $\rho$ for the radial coordinate in AdS$_4$ and $u$ for the polar coordinate on the internal seven-dimensional space, which controls the relative sizes of the two three-spheres.
The metric 
takes the following form \cite{Freedman:2013oja,Gautason:2023igo}
\def \d {\mathrm{~d} }\def \u{u}
\al{&
\mathrm{d}s_{11}^{2}
=\frac{R^{2}}{4}(Y_{1}Y_{2})^{1/3}
\left(\mathrm{d}s_{\mathrm{AdS}_{4}}^{2}
+\mathrm{d}s_{7}^{2}\right)\ ,\qquad \quad R^2={4N^{2 / 3} \pi^{2 / 3}}{(2 \lambda)^{-1 / 3}} \ell_{p }^2\ ,\\
&A_3  =-i\frac {R^3}8\left(3\, \mathcal U \,\text{vol}_{S^3} + 8m|{\varkappa}|\,{\cosh ^{-2}(\rho / 2)}
\big({Y^{-1}_1}{\cos ^4 \u} \,\text{vol}_{S_1^3}+{Y^{-1}_2}{\sin ^4 \u}\, \text{vol}_{S_2^3}\big)\right),\quad m=\mp 1\ .\la{23}
}
There are two supersymmetric background branches, with opposite sign $m=\mp 1$ in the deformation of $A_3$. 
The two branches arise because $S^3$ admits two inequivalent choices of Killing spinor, associated with its global symmetry group $OSp(2|2)_r \times SU(2)_\ell$ or $SU(2)_r \times OSp(2|2)_\ell$ \cite{Freedman:2013oja} while the same R-charge.  In the following, we will choose $m=-1$.
The deformation parameter $\varkappa$ enters through the functions $Y_{1,2}$ and the function
$\mathcal U$, which are defined as
\al{&
Y_1=1+\varkappa\frac{\cos^2 \u}{\cosh^2 \tfrac \rho 2}\ ,\qquad Y_2=1-\varkappa\frac{\sin^2 \u}{\cosh^2 \tfrac \rho 2}\ ,\qquad \\
&\mathcal U=\frac{1}{12}\left(-9 \cosh \rho+\cosh (3 \rho)+16 \varkappa \cos (2 u) \sinh ^4(\rho / 2)\right) .\la{24}
}
 In the limit $\varkappa\to0$, the background reduces smoothly to the undeformed ABJM background.
The AdS$_4$ metric and the 7d metric are written as 
\al{&
\mathrm{~d} s_{\mathrm{EAdS} 4}^2=\d \rho^2 +\sinh^2 \rho \, \d s^2_{S^3}\ ,\qquad \mathrm{~d} s_{7}^2=4 \mathrm{~d} \u^2+4{Y^{-1}_1}{\cos ^2 \u} \mathrm{~d} s_{S_1^3}^2+4{Y^{-1}_2} {\sin ^2 \u}\mathrm{~d} s_{S_2^3}^2\ ,
\la{45}}
where we denote the $S^3_1$ coordinates as $(\phi_1, \phi_2, \phi_3)$, $S_2^3$ coordinates as $(\psi_1,\psi_2,\psi_3)$ and the $S^3$ in AdS$_4$ as $(x_1,x_2,x_3)$. The $S_1^3$ metric is
\be
 \mathrm{d} s_{S_1^3}^2= \d \phi_1^2+\d \phi_2^2+\d \phi_3^2 -2\sin{2\phi_1}\d \phi_2 \d \phi_3\ ,
\ee
and the $S_2^3$ metric follows similarly.\footnote{
We choose opposite orientations for the two internal three-spheres
in the angular charts used here:
$ \operatorname{vol}(S^3_1)=\cos(2\phi_1)\,d\phi_1\wedge d\phi_2\wedge d\phi_3,
 \operatorname{vol}(S^3_2)=-\cos(2\psi_1)\,d\psi_1\wedge d\psi_2\wedge d\psi_3$, which is compatible with
the diagonal Hopf reduction of \cite{Gautason:2023igo}. }
The one-parameter deformation preserves the round metric and continuous isometries of each \(S^3\) factor on the covering space, while modifying their relative warp factors through $Y_1(u,\rho)$ and $Y_2(u,\rho)$.

The one-instanton sectors
are organised as a sum of M-theory semiclassical path integrals near the M2-brane saddles
\def\n{\mathbf n}
\be
\mathcal Z_{\rm M2}^{\rm inst }=\sum_\n \mathcal Z_\n\ ,\qquad \mathcal Z_\n=\int[D\Phi]\,e^{-S_\n[\Phi]}=e^{-(\Gamma_{0,\n}+\Gamma_{1,\n}+\Gamma_{2,\n}+...)}\ ,
\ee
where $\Phi$ denotes the physical bosonic and fermionic fluctuations
after gauge fixing and $\n$ labels M2-brane saddles contributiong to instanton sectors. The expansion of the classical action around the instanton saddles take the form
\be
S_\n=S_{{0},\n}+S_{2,\n}+\mathrm T_2^{-1}S_{4,\n}+...\ ,\qquad \mathrm T_2=T_2\,  \mathrm R ^3\ ,\qquad \R^2=\frac{R^2}{(1+\varkappa)^{2/3}}\ ,\la{223}
\ee
with $T_2=(4\pi^2 \ell_{\rm P}^3)^{-1}$ being the   membrane tension and $\mathrm R$ is the mass-deformed radius at the saddle point. 
The classical action determines the
instanton exponential, while the Gaussian integral over $S_{2,\n}$
determines the one-loop prefactor. 
For the case considered in this paper, the action contains no cubic terms.
For an isolated saddle without
zero modes, the first inverse-tension correction to its free energy
contains
\be
f=-\log \mathcal Z=\mathrm{T}_2  {f}_0+{f}_1+\mathrm{T}_2^{-1} {f}_2+... \ ,\qquad 
f_{2,\n}=\langle S_{4,\n}\rangle_0\ .
\ee
When zero modes are present, they must be separated from the
Gaussian fluctuations and treated independently; see \cite{Gautason:2023igo,Kurlyand:2026yke,Tseytlin:2026dhy}.
Consider the following two M2-brane solutions in this mass-deformed background:\footnote{At $u=0$, the $S_2^3$ collapses because its metric is proportional to $\sin^2u$.  The values of the coordinates
$\psi_i$  do not distinguish different points of the
target space at the classical embedding.  We have a freedom to choose
$\psi_i(\xi)$; they represent a freedom in the
degenerate angular parametrization.  We choose
$\psi_3=\xi_3$ so that the third world-volume coordinate is aligned
with the diagonal Hopf direction used to implement the M-theory
$\mathbb Z_k$ quotient.}
\al{&
\text{soln 1}:\quad \phi_1= {\xi_1}{}\ ,\quad \phi_2 ={\xi_2}\ , \quad \phi_3 =\psi_3={\xi_3} \ ,\quad  \u=0\ ,\la{2100}
\\&\text{soln 2}:\quad 
\psi_1=\xi_1\ ,\quad \psi_2=\xi_2\ ,\quad \phi_3 =\psi_3={\xi_3} \ ,\;\;\;u=\frac{\pi}{2}\ , 
\la{210b}}
where the solution 1 is located at $u=0$ and solution 2 is at $u=\frac \pi2 $. 
The remaining target-space coordinates are set to zero. These embeddings lift the strings wrapping $\mathbb{CP}^1$ in \cite{Gautason:2023igo}.
The Euclidean M2-branes have $S^3/\mathbb Z_k$ world-volume. 
This paper focuses on solution 1 in \rf{2100}; the results for solution 2 follow from the identification
\be
u\to \frac{\pi}{2}-u\ ,\qquad \qquad 
S_1^3\leftrightarrow S_2^3\ ,\qquad \qquad 
\varkappa\to-\varkappa \ . \la{227}
\ee
The classical on-shell action from \rf{2100} is 
\be
S_{\rm cl} \equiv \Gamma_0=({1- \varkappa })\frac{2\pi^2}k \mathrm T_2
\ ,\qquad \mathrm T_2=\R^3T_2=\frac{\R^3}{(2\pi)^2 \ell_{\mathrm P}^3}\equiv\frac{\sqrt{2Nk}}{\pi({1+\varkappa})}\ ,
\la{218}
\ee
where 
$\mathrm T_2$ is the dimensionless tension. 
  In a fixed-$N$ interpretation, rewrite the on-shell actions in terms of $N$, we find 
\be
S_{\rm cl} \equiv \Gamma_0=2\pi \sqrt{\frac{2N}{k}}\frac{1- \varkappa }{1+\varkappa}\ ,
\ee
where the result matches the exponential terms in \rf{2214}.
The $u=\frac \pi 2$ solution in \rf{210b} contributes to the other diagonal two exponential terms in \rf{2214} with $\tau_1=\tau_2=-1$. 
At leading order in large $N$, the perturbative grand potential gives
\be
N\simeq C(\varkappa)\mu_*^2\ ,\qquad C(\varkappa)=\frac{2}{\pi^2 k(1-\varkappa^2)^2}\ ,
\qquad \mu_*=\pi\sqrt{\frac{kN}{2}}\,(1-\varkappa^2)\ .\la{215}
\ee
Consequently, the action of the $u=0$ saddle, expressed in terms of the chemical potential, is \be
S_{\rm cl} \equiv \Gamma_0=\frac{4\mu_*}{k(1-\varkappa^2)}\frac{1-\varkappa}{1+\varkappa}=\dfrac{4\mu_*}{k(1+\varkappa)^2}\ .\la{231}
\ee
The $u=\pi/2$ saddle analogously gives
$4\mu_*/[k(1-\varkappa)^2]$, matching to the  exponential weights $(\tau_1,\tau_2)\in \{(+,+),(-,-)\}$  in
\rf{28} via  grand canonical ensemble interpretation \cite{Gautason:2025plx}.

The one-loop result  for $u=0,\pi/2$ saddles in equations \rf{2100},\rf{210b}  are
\al{&u=0:\qquad 
\Gamma_1 
 =2\log\left[2\sin\tfrac{2\pi}{k(1+\vk)}\right]\ ,\qquad Z_{1,\mathrm{det}}   =\frac1{4\sin^2\!\frac{2\pi}{k(1+\vk)}}\ ,\la{230}\\
 &u=\frac \pi 2:\qquad 
\Gamma_1 
 =2\log\left[2\sin\tfrac{2\pi}{k(1-\vk)}\right]\ ,\qquad Z_{1,\mathrm{det}}   =\frac1{4\sin^2\!\frac{2\pi}{k(1-\vk)}}\ .
}
 They have the same functional form as the coefficient of the corresponding
diagonal term of $\gamma_{\tau_1,\tau_2}$ in \rf{29}. The one-loop result for saddle solution  at $u=0$  in \rf{2100} is compared to the $(+,+)$ instanton  in \rf{29}; and the result for the  saddle solution  at $u=\frac \pi 2$ in \rf{210b} is compared to the $(-,-)$ instanton.

Beyond the Gaussian approximation, we expand the M2 action to quartic order for the $u=0$ saddle \rf{2100} which correspond to the $(+.+)$ instanton in \rf{29}.
The two-loop result provides further evidence in favour of the M2-ensemble proposal  \cite{Gautason:2025plx}. 
The bosonic two-loop term gives 
\al{
f_{4b}=-6 \Delta^2-\frac{16\vk(\vk+3)}{3\,\qq^4}Q^2+\frac{16\vk}{\qq}G_{z,3}^2  \ ,\qquad Q\equiv 2G_X+(1-\vk)G_z\ ,
}
where  $G_{X}, G_{z}$ are bosonic Green's functions for the bosonic fluctuations labelled by $X$ and $z$, $G_{z,3}$ is the derivative coincident-point Green's function with respect to the fibre coordinate. $\Delta$ is an anisotropy contribution written in terms of the bosonic two-derivative coincident-point Green's functions, see also \rf{55}.
Similarly, the four-fermion and two-boson-two-fermion mixed term contribute as
\al{&
f_{4f}=-6\,\Delta^2-\frac{16\vk(\vk+3)}{3\,\qq^4}\,Q^2+\frac{16\vk}{\qq}\,G_{z,3}^2 =f_{4b}\ ,
\\
&
f_{2b2f}=12\,\Delta^2+\frac{32\vk(\vk+3)}{3\qq^4}\,Q^2-\frac{32\vk}{\qq}\,G_{z,3}^2=-2f_{4b}\ .
}
Individually, these sectors do not give zero free energy.
However, in total, the two-loop free energy is:
\be
f_2\equiv \langle S_{4}\rangle_0=V(f_{4b}+f_{2b2f}+f_{4f})=V(f_{4b}-2f_{4b}+f_{4b})=0\ .
\ee
The vanishing two-loop free energy   with individual contributions from different sectors depending on $\vk$ provides a one-parameter family of tests in support of the grand-canonical interpretation. Our  analysis is restricted to $k>2$ and
$\varkappa\in(0,1)$.  For $k=2$, with $\vk\to 0$, additional zero modes appear, which require separate treatment. For $k=1$, the spectrum contains negative modes for all $\vk\in[0,1)$.

For the mixed sectors $(\tau_1,\tau_2)=(+,-)$ and $(-,+)$ in \rf{28},  the coefficients in \rf{29} were tested against high-precision finite-$N$ data in \cite{Nosaka:2024gle}. More recently, these contributions were reproduced by an equivariant-localization calculation of M2-brane instantons \cite{BenettiGenolini:2026gjn}. As noted in these references, the opposite-sign terms differ from the leading type-IIA result of \cite{Gautason:2023igo}. 
These observations motivate the search for additional supersymmetric M2 embeddings that could account for the mixed instanton coefficients.  A candidate embedding is discussed in appendix \ref{app:F}, with its classical action reproducing the exponential weights in \rf{29}.   A complete test requires an independent analysis of the kappa-symmetry conditions, quadratic fluctuation operators, and collective-coordinate measure,  which is not included in this work.

\section{One-loop free energy}
\def \u{u}
 \la{sec:M2}
The bosonic part of the M2-brane action $S_B$ consists of a volume part $S_V$ and a Wess-Zumino part $S_{WZ}$:
\al{
S_B&=S_V+S_{\rm WZ}\ ,\nonumber\\
S_V&=T_2\int_{\mathcal M_3}\mathrm{d}^3\xi\,\sqrt{\det h}\ , \qquad S_{\rm WZ} =iT_2\int_{\mathcal M_3}P[A_3]\ ,
\la{299}\qquad h_{mn}=\partial_mX^M\partial_nX^N G_{MN}\ ,
}
where $P[A_3]$ denotes the pullback of the
three-form potential to the membrane world-volume $\mathcal M_3$.
For the embedding \rf{2100}, the induced metric is
\be
\mathrm ds_{\rm M2}^{2}
=
\mathrm R^{2}\left[
\mathrm d\xi_{1}^{2}
+\left(\mathrm d\xi_{2}
-\sin(2\xi_{1})\,\mathrm d\xi_{3}\right)^{2}
+\cos^{2}(2\xi_{1})\,\mathrm d\xi_{3}^{2}
\right]
\equiv \R^2g_{mn}\mathrm{d}\xi^m\mathrm{d}\xi^n\ ,\quad \R^2=\frac{R^2}{(1+\varkappa)^{2/3}}\ .
\la{32}
\ee
The world-volume is the lens space $S^3/\mathbb Z_k$. The   contributions to the classical action are 
\be
S_V=V\mathrm T_2\ ,\qquad S_{\rm WZ}
=-\varkappa\,
V\mathrm T_2\ ,\qquad 
V=\frac{2\pi^2}{k}\ ,
\la{217c}
\ee
where $ \mathrm T_2 $ is the dimensionless tension defined in \rf{218}. Combining the volume and Wess--Zumino terms, the on-shell action is 
\be
 S_{\rm cl}|_{u=0}
=S_V+S_{\rm WZ}
=(1-\varkappa)V\mathrm T_2=2\pi\sqrt{\frac{2N}{k}}\,
 \frac{1-\varkappa}{1+\varkappa}\ ,
\la{35}
\ee
 recovering the exponents in \rf{2214}.  The result for the second embedding follows from the transformation \rf{227}. The classical result exhibits the splitting of the instanton weights induced by the mass deformation. For
$\varkappa\neq0$, the $u=0$ and
$u=\pi/2$ embeddings acquire the actions written in chemical potential as
\be
 S_{\rm cl}|_{u=0}
 =\frac{4\mu_*}{k(1+\varkappa)^2}\ , \qquad S_{\rm cl}|_{u=\pi/2}  =\frac{4\mu_*}{k(1-\varkappa)^2}\ .
\ee
These  reproduce the exponential weights of the two diagonal sectors $(\tau_1,\tau_2)=(+,+)$ and $(-,-)$ in the mass-deformed grand potential.

\subsubsection*{The spectrum}

For quadratic fluctuations, the bosonic operators\footnote{In this section, we rescale the $S^2$ metric to unit radius. This gives a factor of $1/4$ in the bosonic masses and $1/2$ in the fermionic masses (following \cite{Beccaria:2023ujc}).} are summarised as follows:
\al{&
\mathcal O_\alpha=-\nabla^2+  M^2_\alpha\ ,\qquad   M_X^2=\tfrac{4\vk}{(1+\vk)^2}
\ ,\qquad  M_z^2=\tfrac{\vk(\vk+2)-3}{(1+\vk)^2}\ ,\quad\qquad\alpha\in\{X,z\}\ .
}
Here $X^i$, $i=1,\ldots,4$, are four real scalar fluctuations
in the AdS$_4$ directions, while $z^\mu$, $\mu=1,2$, are two
complex scalar fluctuations in the internal directions; see
appendix \ref{app:B}. The fields $X^i$ are neutral under the
normal-bundle $U(1)$ connection, whereas $z^\mu$ have charge
$+1$. Thus
\be
 D_m z^\mu=(\partial_m+i\delta_{m3})z^\mu, \qquad D_m\bar z_\mu=(\partial_m-i\delta_{m3})\bar z_\mu,
 \label{ee3}
\ee
while $D_mX^i=\partial_mX^i$. The derivative
\eqref{ee3} is written in the local
worldvolume coordinates used in appendix \ref{app:B}.
Writing the three-dimensional fluctuation operators in terms of
operators on unit-radius $S^2$ and Kaluza--Klein modes along the Hopf $U(1)$ fibre,
the charges and masses are
\al{&
q_X=nk\ ,\qquad \quad\quad  \quad\quad  
 \  4\mathsf  M_X^2= n^2k^2+M_X^2\la{41}
\ ,\qquad\\
&
q_z=nk+1\ ,\qquad\quad\quad  \quad   4\mathsf M_z^2= (nk+1)^2+M_z^2 \ ,\la{42}
}
where $k$ is the level number and $n$ is the KK mode number and $\mathsf M_{\alpha}$ label the effective 2d masses.
The bosonic quadratic operators have the same structure as the undeformed case \cite{Beccaria:2023ujc}. The charges $q$ of the fluctuations under
this $U(1)$ are therefore unchanged.  The masses are changed; they are determined by the curvature and the four-form flux transverse to the membrane\footnote{This simplification uses the
$SO(4)\times SO(4)$ symmetry of the one-parameter deformation background. For a
deformation with two independent parameters, as considered in
\cite{Nosaka:2024gle}, the eleven-dimensional uplift is expected to have
less symmetry. The relevant three-cycle and its normal-bundle connection
may then be deformed, and the fluctuation operators need not remain
diagonal in $SU(2)$ representations. The  monopole-harmonic or diagonal
Wigner-function analysis used in the following sections may require modification.}.
 \def \e{\mathrm e}
 The deformation likewise modifies the fermionic fluctuation operator through the mass parameters
 The Dirac operator in this case is 
\al{&
i\Gamma^m\mathscr D_m
= i\Gamma^mD_m+M\Gamma_* \ ,\quad \\
&D_m=\partial_m+\frac 14 \partial_m \mathcal X^M\,\omega_M\,^{AB}\Gamma_{AB}\ ,\quad M=-\frac{(3-\varkappa)}
{4(1+\varkappa)}\ ,
} The eleven-dimensional fermions $\theta$ are subject to a kappa-symmetry gauge choice that imposes the projection condition
\be
\Gamma_\kappa \theta=-\sigma \theta\ ,\qquad\qquad  \Gamma_\kappa =-i \Gamma_{123} \ .\la{47}
\ee
It is useful to also define the following projectors
\al{&
  P_C=\tfrac 12 (1-\sigma \Gamma_*)\ ,\qquad P_N=\tfrac 12 (1+\sigma \Gamma_*)\ ,\qquad 
 \Gamma_*=\Gamma_{89\,10\,11}\ ,\la{48}\\
 & \mathcal T_C=\tfrac i2(\Gamma_{\underline{45}}-\Gamma_{\underline{67}})=i\Gamma_{45}P_C \ ,\quad\qquad  \mathcal {T}_N=\mathrm{i} \Gamma_{89} P_N\la{49}\ .
}
These project the fermions into four sectors 
\al{
&P_C\theta=\vartheta_C\ ,\ \ \qquad\ \qquad P_N\theta=\vartheta_N\ ,\ \\\
& \mathcal T_C \vartheta_{C,\pm} =\pm \vartheta_{C,\pm}\ ,\quad \mathcal T_N \vartheta_{N,\pm} =\pm \vartheta_{N,\pm}\ , \quad\ \  \mathcal T_C\vartheta_N= \mathcal T_N\vartheta_C=0\ .
}
The three-dimensional fluctuation operators can be written in terms of
operators on $S^2$ and a tower of KK modes on the Hopf fibre direction.  The Dirac operator then rewrites as 
\al{&
i\Gamma^m\mathscr D_m =i\Gamma^{\hat a }\;\e^{\hat m}\:_{\hat a}\big(\nabla_{\hat m}- iq A_{\hat m}\big)+ \Gamma_{3}\mathsf M_1+\mathsf M_2\  ,\qquad \hat u,\hat a=1,2\la{329}
\ ,
}
with the following  components
\al{
&q=nk+\mathcal T_C\ ,\qquad   \mathsf M_1=-\tfrac{1}2nk-\tfrac {1}{2}\mathcal T_C\ ,\qquad  \\
&\mathsf M_2= -\tfrac {i}4 \Gamma_{123}+ M\Gamma_*=
-\frac{\sigma}{4}
-\frac{3-\varkappa}
       {4(1+\varkappa)}\Gamma_*\ .
}
The projection condition separates the fermionic components into sectors, summarised as follows:
\al{
&\vartheta_{C,+}:\qquad q=nk+1\ ,\qquad \mathsf M_1=-\frac{nk+1}2\ , \qquad  \mathsf M_2=\frac{1-\varkappa}
       {2(1+\varkappa)}\ ,\la{415}\\
&\vartheta_{C,-}:\qquad q=nk-1\ ,\qquad \mathsf M_1=-\frac{nk-1}2\ ,\qquad \mathsf M_2=\frac{1-\varkappa}
       {2(1+\varkappa)}\ , \la{416}\\
&\vartheta_{N,\pm}:\qquad q=nk\ ,\quad \qquad \ \,\,\mathsf M_1=-\frac{nk}2\ ,\qquad \quad \;\;\,\mathsf M_2=
-\frac{1}
        {1+\varkappa}\ .\la{417}
}
We comment on the features of the quadratic spectrum. 
1. The deformed background preserves the $S^3/\mathbb Z_k$ worldvolume metric up to a rescaling of the radius to $\R$\footnote{This  is special to the M2 embeddings in \rf{2100} and \rf{210b}. For the candidate mixed embedding, with worldvolume
along the $u$ direction, the induced metric is deformed. Their spectra
need not organize into $SU(2)$ multiplets.}. 
 The dependence on
$\varkappa$   enters only through the bosonic mass terms and
the  fermion mass $M_2$.
2. For $m\sigma=+1$, the dimensionless quadratic spectrum reduces to the
undeformed case. Therefore, the undeformed bosonic and fermionic zero modes remain. The corresponding Gaussian determinant
is understood as a {reduced determinant}, and the zero modes are
treated separately through their collective-coordinate measure \cite{Tseytlin:2026dhy}. For $m\sigma=-1$, the bosonic and fermionic masses are deformed.
For generic $\varkappa\in(0,1)$, these lift the zero modes of the
undeformed saddle.

The bosonic and fermionic one-loop determinant in this monopole background can be written as\footnote{
The restriction $\ell^2\neq\chi$ makes the definition applicable also
when zero modes are present, in which case it represents a reduced
determinant. In the $m\sigma=-1$, $\vk\in (0,1)$ sector considered below,
we show that no eigenvalue vanishes. Consequently, the restriction is
vacuous and $s_p(\chi)$ gives the full determinant.
}   \cite{Beccaria:2023ujc}:
 \al{ &
 \log \operatorname{det}\left[L^2\left(-D^2+\mathsf M^2\right)\right]\equiv s_p(\chi), \quad \quad p=\frac{|q|+1}{2}, \quad \quad \chi=\frac{1}{4}+\frac{q^2}{4}-\mathsf M^2 \ ,\quad \la{336}\\
& \log \operatorname{det}\left[L\left(i \slashed D+\mathsf M_1 \sigma_3+\mathsf M_2\right)\right]\equiv \widetilde{s}_p(\chi ; \mathrm{w}), \quad  p=\frac{|q|}{2}, \quad \chi=\frac{q^2}{4}-\mathsf M_1^2+\mathsf M_2^2\ .\quad
}
The functions $s_p(\chi)$ and $\widetilde{s}_p(\chi ; \mathrm{w})$ are written in terms of the sum over logarithms of eigenvalues of the Laplace operator
 \cite{Wu:1976ge,Dolan:2003bj}:
 \be
 s_p(\chi) \equiv \sum_{\ell=p, \ell^2 \neq \chi}^{\infty} 2 \ell \log \left(\ell^2-\chi\right),\qquad \widetilde{s}_p(\chi ; \mathrm{w}) \equiv 2 p \log \mathrm{w}+s_{p+1}(\chi)\ ,
 \qquad  \mathrm{w}=\left|\operatorname{sign}(q) \mathsf M_1+\mathsf M_2\right| \ ,
 \ee 
 where $\ell=p,p+1,p+2,...\ $.

 \subsubsection*{Zero and negative  modes}
 Eigenvalues entering in \rf{336} mean there are zero modes if $\ell^2=\chi$ or  $\mathrm w=0$.
For $\varkappa=0$, this equation is satisfied at $n=0$ for both the AdS$_4$ and the $\mathbb{CP}^3$ modes, giving 12 bosonic zero modes in total \cite{Beccaria:2023ujc}; similarly, there are 12 real fermionic zero modes. The same applies when $\vk\in(0,1)$ and $m\sigma=1$, since the quadratic action reduces to the undeformed one. For $m\sigma=-1$, we have
\be
  \chi_X=\chi_C=\frac{(1-\vk)^2}{4(1+\vk)^2}\\ ,\qquad \text{and}\qquad 
\chi_z=\chi_N=\frac1{(1+\vk)^2}\ ,\qquad \chi_X\in(0,\frac 14)\ ,\quad \,\chi_z\in(\frac 14,1)\ .
\ee
At $n=0$, the lowest allowed scalar levels are $\ell=1/2$ for
the neutral $X$ fields and $\ell=1$ for the charged $z$ fields. As a result, 
$\ell^2-\chi_X>0, \ \ell^2-\chi_z>0$; the bosonic quadratic operator has no zero or negative modes.
The lowest values of $\ell$ for fermions are $\ell=\frac32$ for $\vartheta_C$ and $\ell=1$ for $\vartheta_N$\footnote{For $\vartheta_C$ at $n=0$ the charge is $q=\mp1$, so $p=\frac12$: the level
$\ell=\frac12$ consists of a single unpaired mode with eigenvalue
$\mathrm w=\frac{\vk}{1+\vk}$, and the paired levels start at $\ell=\frac32$. Similarly for $\vartheta_N$, the level starts at $\ell=1$.}; this means $\ell^2-\chi_C>0, \ \ell^2-\chi_N>0$. 
Together with $\mathrm w\neq 0$ for both $\vartheta_C$ and $\vartheta_N$, there are no fermionic zero or negative modes at $n=0$. 
At nonzero KK level $n\neq 0$, a zero mode\footnote{At $n\neq0$ the only levels that can vanish for $\vk\in(0,1)$ are the lowest level
of $z$ with $nk+1<0$, for which $\ell=\frac12|n|k$, and the unpaired level of
$\vartheta_C$ with $|q|=|n|k-1$; both give \rf{425}.} 
require
\begin{equation}
 |n|k=\frac{2}{1+\vk}\ .
\la{425}
\end{equation}
For $\vk\in (0,1)$,  $\frac{2}{1+\vk}\in (1,2)$, while $n,k \in \mathbb Z$. 
Therefore \rf{425} has no solution
for any positive integer $k$. The spectrum of the $m \sigma=-1$ deformed case is free of zero modes;
its Gaussian integral is described by ordinary determinants.

For \rf{340}, zero and negative modes require special care at certain values of $\vk$. For the $u=\pi/2$ saddle, define $b=(1-\vk)^{-1}>1$, so that
$\chi_X=\chi_C=(b-\tfrac12)^2>\tfrac14$ and $\chi_z=\chi_N=b^2>1$. Zero modes occur at
\be
2b=|n|k+2j\ ,\qquad n\in\mathbb{Z}\ ,\quad j=0,1,2,\dots\ ,\quad (n,j)\neq(0,0)\ .
\la{zmcond}
\ee
Away from the values \rf{zmcond} there   are negative
modes. The smallest solution of \rf{zmcond} is $2b=\min(k,4)$, so for
$
\vk\in(0,1-\frac{2}{\min(k,4)} )
$
the only levels with $\ell^2<\chi$ are the lowest $X$ and $z$ levels at $n=0$,
\be
\ell^2-\chi_X=-b(b-1)<0\ ,\qquad \ell^2-\chi_z=-(b^2-1)<0\ ,
\ee
which give twelve real negative modes: the directions that are lifted by the
deformation, now with the opposite sign. Each time $\vk$ crosses one of the values
\rf{zmcond} further levels become negative. Negative levels enter $\Gamma_1$ with
even total weight and therefore produce no phase. For $\vk$ away from the values with zero modes \rf{zmcond} with $j=0$ the one-loop factor given by the $u=0$ result with
$\vk\to-\vk$ is in agreement with
$\gamma_{-,-}$.

\subsubsection*{One-loop determinant}
Following \cite{Beccaria:2023ujc}, we apply spectral zeta function regularisation for the $m\sigma=-1$ branch. Rewrite the logarithm of the determinant as spectral zeta functions 
\be
\log \operatorname{det} \Delta_{I,n}=-\zeta_{I,n}(0) \log \left(\Lambda^2\right)+(\log \operatorname{det} \Delta_{I,n})_{\mathrm{fin}}, \quad(\log \operatorname{det} \Delta_{I,n})_{\mathrm{fin}}=-\zeta_{I,n}^{\prime}(0)\ ,
\ee
where $I\in\{X, z, \vartheta_C,\vartheta_N\}$ label the different sector contributions and $n$ is the KK mode label. The one-loop effective action sums over the contribution from the fermionic and bosonic contributions from different sectors in \rf{41}-\rf{42} and \rf{415}-\rf{417} and  over the KK modes 
\al{&
\Gamma_1=\sum_{n=-\infty}^\infty\sum_{I}(-1)^{F_I}\log \operatorname{det} \Delta_{I,n}=-\zeta_{\text{tot}}(0) \log \left(\Lambda\right)+\Gamma^{\mathrm{ fin}}_1\ ,\\
&\zeta_{\mathrm{tot}}=2\sum_{n=-\infty}^\infty\sum_I(-1)^{F_I}\zeta_{I,n}\ ,\quad \Gamma^{\mathrm{ fin}}_1=-\sum_{n=-\infty}^\infty\sum_I(-1)^{F_I}\zeta_{I,n}^{\prime}(0)\ ,
}
 The bosonic and fermionic coefficients in $\Gamma_1$ are 
\al{
\zeta_{B,n}(0)&=2\zeta_{X,n}(0)+2\zeta_{z,n}(0)
=\frac13-n^2k^2-nk-2b+4b^2\ ,\\
\zeta_{F,n}(0)&=\zeta_{C+,n}(0)+\zeta_{C-,n}(0)
+\zeta_{N+,n}(0)+\zeta_{N-,n}(0)\nonumber\\
&=-\frac76-n^2k^2+2a^2+2b^2
=-\frac23-n^2k^2-2b+4b^2\ ,
}
where  $b=(1+ \varkappa)^{-1}, \;a=b-\tfrac12$. 
The boson--fermion subtraction explicitly cancels both the quadratic KK
term and  deformation-dependent term:
\al{
\zeta_{{\rm tot},n}(0)=2\sum_I\zeta_{I,n}=2\zeta_{B,n}(0)-2\zeta_{F,n}(0) = 2-2nk\ ,\qquad  \zeta_{\rm tot}(0)=\sum_{n}(2-2nk)=0\ .
}
The one-loop effective action is free of logarithmic UV divergence\footnote{The worldvolume $S^3/\mathbb Z_k$ is closed and odd-dimensional. The heat-kernel coefficient controlling the log divergence vanishes; there is no logarithmic divergence.   }. The mass deformation does not alter
the UV structure of the fluctuations.
We also notice the identity:
\begin{equation}
s_p(\chi)-s_{p+1}(\chi)=2p\log(p^2-\chi).
\end{equation}
For the KK zero modes,
for $\frac 12<b<1$, all the following eigenvalues are nonzero:
\begin{align}
\Gamma_0^{\rm fin}
={}&2\big[s_{1/2}(a^2)+s_1(b^2)
-\log(1-b)-s_{3/2}(a^2)-s_1(b^2)\big]=2\log\frac{\frac14-a^2}{1-b}
= 2\log b \ .
\end{align}
Both the numerator and the denominator vanish linearly as $\varkappa\to0$. The  zero modes of the undeformed spectrum therefore come in
boson--fermion pairs $X\leftrightarrow\vartheta_C$, $z\leftrightarrow\vartheta_N$; cancellation is also seen in their lifted expression.  The deformation acts as a regulator
compatible with supersymmetry; the limit $\varkappa\to0$ reproduces the undeformed
$n=0$ result $\Gamma_0^{\rm fin}=0$.
For $\varkappa\in(0,1)$, $\Gamma_0^{\rm fin}\in(-2\log 2,0)$,
the deformation gives non-zero  $n=0$ contribution to the partition function.

For the finite nonzero-KK contributions $\Gamma_B$ and $\Gamma_F$ give 
\begin{align}
\Gamma_B-\Gamma_F=2\sum_{n=1}^{\infty}\Big[&
s_{\frac{nk}{2}}(b^2)-s_{\frac{nk}{2}+1}(b^2)
+s_{\frac{nk+1}{2}}(a^2)-s_{\frac{nk+3}{2}}(a^2)
-(nk+1)\log\big(\tfrac{nk}{2}+1-b\big)\nonumber\\&-(nk-1)\log\big(\tfrac{nk}{2}-b\big)
-2nk\log\big(\tfrac{nk}{2}+b\big)\Big]=2\sum_{n=1}^{\infty}\log\big(\tfrac{n^2k^2}{4}-b^2\big).
\end{align}
Together with the 
zero KK level, this gives 
\begin{equation}
\Gamma_1 (k,\varkappa)=\Gamma_{1}^{\rm fin}=\Gamma_0^{\rm fin}+\Gamma_B-\Gamma_F
=2\log\left[2\sin\tfrac{2\pi}{k(1+\vk)}\right],
\end{equation}
The one-loop partition function is
\begin{equation}
 \begin{aligned}
Z^{u=0}_{1} (k,\varkappa)
 =\frac1{4\sin^2\!\frac{2\pi}{k(1+\vk)}}\ .\la{433}
\end{aligned}
\end{equation}
For $k>2$ the result is smooth for all $\varkappa\in(0,1)$, and its  regulated $\varkappa\to0$ limit reproduces the undeformed result of~\cite{Beccaria:2023ujc}. In this case the $n=0$ zero modes of the undeformed spectrum cancel in boson--fermion pairs. For $k=2$ the result is finite for $\varkappa\in(0,1)$ but diverges as $Z_{1}\simeq(4\pi^2\varkappa^2)^{-1}$ when $\varkappa\to0$, reflecting the additional zero modes reappearing in the undeformed limit. For $k=1$ the KK level $|n|=1$ contains a neutral component of $z^\mu$ 
whose constant mode has $\ell^2-\chi_z=\tfrac14-b^2<0$ for all $\varkappa\in[0,1)$.
At $\varkappa=0$, there are the  negative modes; for $k\ge2$
they are projected out by the $\mathbb{Z}_k$ quotient. The deformation  
does not remove this instability.

The $u=0$ saddle reproduces one of the four sectors of the
one-instanton grand potential \rf{28}-\rf{29} of~\cite{Nosaka:2024gle}. Both the classical action \rf{231} and the one-loop determinant match the $(\tau_1,\tau_2)=(+,+)$ term
\be
\Gamma_0=\mu_*\,\omega_{+,+}=\frac{4\mu_*}{k(1+\varkappa)^2}\ ,\qquad
Z^{(u=0)}_{1}=\frac{1}{4\sin^2\frac{2\pi}{k(1+\varkappa)}}=\gamma_{+,+}\ .\la{339}
\ee
The second embedding \rf{210b}, related to the first by \rf{227}, gives
\be
\Gamma_0=\mu_*\,\omega_{-,-}=\frac{4\mu_*}{k(1-\varkappa)^2}\ ,\qquad
Z^{(u=\pi/2)}_{1}=\frac{1}{4\sin^2\frac{2\pi}{k(1-\varkappa)}}=\gamma_{-,-}\ ,\la{340}
\ee
reproducing the other diagonal sector. 
Away from the zero-mode loci \rf{zmcond}, the determinant is obtained by analytic continuation of the $u=0$ expression under $\varkappa\to-\varkappa$. A direct treatment of the negative-mode contour and collective-coordinate measure is left as a separate analysis.
In the undeformed limit the two saddles become
degenerate, and their sum recombines and constitutes the diagonal sector contribution to the term \rf{211}.

 A complementary interpretation of the diagonal one-loop coefficients was also described in \cite{Kurlyand:2026gxi} in footnote 26. Applying monopole-locus counting to the single mass deformation of ABJM, with $\varkappa=2\epsilon$, gives monopole R-charges
$R_\pm=k(1\pm\varkappa)/2$ and reproduces the diagonal instanton actions and prefactors $[2\sin(\pi/R_\pm)]^{-2}$; the
$(-,-)$ result can then be inferred by applying the discrete symmetry.

\def \m {\mathrm m }
\def \n {\mathrm n }
\section{Green's functions}
\la{sec:green}
The classical action and the one-loop determinant fix the exponent and the
prefactor of the M2-brane instanton. The first correction beyond this order comes
from two loops. We discuss the propagators below.
To construct them on the worldvolume $S^3/\mathbb Z_k$, we begin with the Laplace operator on $S^3$, whose eigenfunctions are Wigner functions $\mathrm D^j_{mm'}$ (see appendices \ref{app:D} and \ref{app:E}).
The Green's functions have the same spectral structure as in the undeformed case \cite{Tseytlin:2026dhy}, but with deformation-dependent fluctuation masses.
The coincident Green's functions $G_X,G_z$ are written as Wigner-function sums:
\al{&
\left\langle X^i X^j\right\rangle_0=\delta^{ij} G_X\ ,\qquad\left\langle z^\mu \bar{z}_\nu\right\rangle_0=\delta^\mu{ }_\nu G_z\ , \qquad\left\langle z^\mu z^\nu\right\rangle_0=0 \ .\la{051}
}
The bosonic one-derivative propagators can be nonzero only along the fibre direction:
\al{&
\left\langle \nabla_{ a} X^i X^j\right\rangle_0=-i\delta^{ij} \delta_{a3}G_{X,3}=0\ ,\qquad  \langle(\nabla_a z^\mu)\bar z_\nu\rangle_0=-\langle z^\mu(\nabla_a\bar z_\nu)\rangle_0
=-i\delta^\mu{}_\nu\delta_{a3}G_{z,3}\ .\la{52}
}
The bosonic two-derivative propagators are 
\al{&
\left\langle \nabla_{ a} X^i \nabla_bX^j\right\rangle_0=\delta^{ij}\left(S_X\right)_{ab}\ ,\qquad \left\langle \nabla_a z^\mu \nabla_b \bar{z}_\nu\right\rangle_0=\delta^\mu{ }_\nu\big[\left(S_z\right)_{ab}-i G_{z,3} \epsilon_{ab 3}\big]\ ,\quad \la{53}\\
&S_\alpha=\text{diag}(P_\alpha,P_\alpha,G_{\alpha,33}),\qquad \qquad G_{\alpha,11}=G_{\alpha,22}=P_\alpha\la{54}
}
In terms of sum over Wigner function eigenvalues, the Green's functions are 
\al{& 
G_{\alpha} =\sum_{n\in \mathbb Z}\sum_{\substack{\ell \geqslant|\lambda  | \\ \ell \equiv \lambda  \bmod 2}}\frac{\ell+1}{V\mathcal B_\alpha}=\sum_{n\in \mathbb Z}G^\alpha_{\lambda}\ ,\qquad   P_\alpha=\sum_{n\in \mathbb Z}\sum_{\substack{\ell \geqslant|\lambda | \\ \ell \equiv \lambda \bmod 2}}
  \frac{(\ell+1)\left[\ell(\ell+2)-\lambda^2\right]}{2V\mathcal B_\alpha}\ .\la{455}
 }
Here $\ell$ labels the $S^3$ angular-momentum. For each field labelled by $\alpha$, the allowed 
weight is $\lambda_\alpha=kn+c_\alpha$, 
 \al{  \mathcal  B_\alpha=\ell(\ell+2)+M^2_\alpha\ ,
&\qquad  \alpha=\{X,z\}\ ,\qquad \lambda=kn+\zeta_\alpha\ , \quad \zeta_X=0\ ,\quad \zeta_Z=1\ .\la{ee6}
}
The condition $\ell\geq|\lambda|$ with
$\ell\equiv\lambda\pmod 2$ is the  Wigner-function
selection rule. $V=2\pi^2/k$ is the volume of the unit
$S^3/\mathbb Z_k$.
The derivative Green's functions are 
\al{
&G_{\alpha,3}=\sum_{n\in \mathbb Z}\lambda\,G^\alpha_{\lambda}\ ,\qquad G_{\alpha,33}=\sum_{n\in \mathbb Z}\lambda ^2\,G^\alpha_\lambda\ , \qquad}
We note that $G_{X,3}=0$, since the contributions with weights $kn$ and $-kn$
cancel in the summation. 
The two-derivative sums distinguish the Hopf-fibre direction from
the two transverse directions. In particular,
 the trace of the two-derivative Green's function $S_\alpha$ has different  fibre component $G_{\alpha,33}$ and transverse components $P_\alpha$ for  $k>2$, see  \rf{54}, i.e., there is anisotropy in the two-derivative Green's function\footnote{The $\mathbb Z_k$ projection restricts the
allowed mode numbers to $2m'=\lambda=nk+\zeta_\alpha,\; n\in\mathbb Z,$ where $\zeta_X=0$ and $\zeta_z=1$. For $k=1$, every allowed covering-sphere mode satisfies this condition. For $k=2$, the neutral $X$ field retains even values of $\lambda$, while the charge-one $z$ field retains odd values. For $k>2$, each field retains a single residue class modulo $k$. See the discussion near \rf{d8} in appendix \ref{app:D}.
 }. 
 It would be useful to introduce the traces with $T_\alpha$ and $U_\alpha$  and the anisotropy parameter $\Delta$
\be
T_\alpha=\tr S_\alpha=2P_\alpha+G_{\alpha,33}\ ,\qquad U_\alpha=\tr S_\alpha^2\ ,\qquad 
\Delta=G_{X,33}+G_{z,33}-\tfrac13\,(T_X+T_z)\ .
\la{55}
\ee
For $k>2$, the fibre component $G_{\alpha,33}$   differs from the transverse one
$P_\alpha$, and $\Delta\neq0$.  For $0<\varkappa<1$ the quadratic operators have no zero modes, and with $\delta(0)=0$ the equation of motion gives
\be
T_\alpha= -M_\alpha^2\,G_\alpha\ ,
\la{56}
\ee
see \rf{dd16}-\rf{e515}. This replaces the zero-mode projector terms of the undeformed
case~\cite{Tseytlin:2026dhy}.

Let us  introduce the notation  $\mathcal S_{\mu \nu},\, \mu ,\nu\in \{\circ,1,2,3\}$ 
for fermionic coincident Green's functions
\al{&
\mathcal S_{\mu \nu}=\langle\mathscr D_\mu \theta \mathscr D_\nu\bar \theta\rangle \ ,\qquad \mathscr D_\circ \theta=\theta\ ,\qquad \\
&
\mathcal S_{\circ\circ}\equiv G_\theta=\langle\theta\bar\theta\rangle ,\qquad
\mathcal S_{a\circ }\equiv G_{\theta,a}=\langle \mathscr D_a\theta\,\bar\theta\rangle\ ,\qquad
E_\theta=\Gamma^aG_{\theta,a}\ .
}
These can be written in terms of different projectors  $P_C$, $P_N$,
$T_C=\Gamma_3\mathcal T_C$ and $T_N=\Gamma_3\mathcal T_N$ in \rf{48}-\rf{49}:
\be
G_\theta=-i\big(s_CP_C+s_NP_N+v_CT_C+v_NT_N\big)\ ,\qquad
\Gamma_3G_{\theta,3}=p_CP_C+p_NP_N+q_CT_C+q_NT_N\ .\la{58}
\ee
The fermionic
coincident coefficients in \rf{58} are then expressed through the bosonic ones by acting on the projected fermions
\al{
s_C&=G_{z,3}-\tfrac2\qq\,G_X\ ,\qquad s_N=G_{z,3}+\tfrac{1-\vk}{\qq}\,G_z\ ,\qquad  v_N=q_N=0\ ,\qquad v_C=-G_{z,3}\ ,\qquad q_C=-\tfrac{4\vk}{3\qq}\,G_{z,3}\ ,\nonumber\\
p_C&=G_{X,33}+\tfrac{M_X^2}{3}\,G_X+\tfrac{4\vk}{3\qq}\,G_{z,3}\ ,\qquad
p_N=G_{z,33}+\tfrac{M_z^2}{3}\,G_z-\tfrac{4\vk}{3\qq}\,G_{z,3}\ ,\qquad \qq=1+\vk\ .
\la{59}
}
This reduction follows from the form of the inverse of the  projected Dirac operator with its  denominator
$\ell(\ell+2)+M_S^2$.
After the spinor projectors, the numerator produces sums of scalar terms, which are then related to the bosonic moments (see appendix \ref{app:E}).

The coincident Green's functions have simple poles at $\vk=0$. They come from the levels that are lifted by the deformation, whose eigenvalues are of order $\vk$ and which become the zero modes of the undeformed instanton. Each such level contributes the inverse of its eigenvalue to the mode sum, giving
\be
G_X\simeq\frac{\qq^2}{4\vk V}+...\ ,\qquad
G_z\simeq\frac{\qq^2}{2\vk(\vk+2)V}+...\ ,\qquad
s_C\simeq-\frac{\qq}{4\vk V}+...\ ,\qquad
s_N\simeq\frac{\qq}{2\vk V}+...\ .
\ee
If these contributions are subtracted, the
limit $\vk\to0$ reproduces the Green's functions projected on the non-zero modes
used in \cite{Tseytlin:2026dhy}.

\section{Two-loop free energy}
\la{sec:2loop}

For the two-loop correction, we expand the M2-brane action around the
classical solution \rf{2100} to quartic order in the fluctuations following \cite{Tseytlin:2026dhy} assuming $m=1,\sigma=-1$,. 
We assume static gauge on $S^3_1$ and the
$\kappa$-symmetry gauge $i\sigma\Gamma_{123}\theta=\theta$, and work on the unit $S^3/\mathbb Z_k$ with
metric $g_{mn}$ in \rf{32}. The fluctuation fields are the four AdS$_4$ scalars $X^r$, the two
complex internal scalars $z^\mu$ and the sixteen-component fermion $\theta=\vt_C+\vt_N$. The
action takes the form
\be
S=S_{0}+S_2+\frac1{\mathrm T_2}\,S_4+\mathcal O\big(\mathrm T_2^{-2}\big)\ ,\qquad
S_4=\int\!\mathrm d^3\xi\,\sqrt g\,\big[\mathcal L_{4b}+\mathcal L_{2b2f}+\mathcal L_{4f}\big]\ ,
\la{510}
\ee
where $\mathrm T_2$ is the dimensionless tension, $g$ is the induced metric and $S_{0}$ is the classical action at the saddle sollution
\rf{35}, and  $S_2$ is the quadratic action. The three terms in
$S_4$ are the four-boson, two-boson--two-fermion and four-fermion vertices. Details are in appendices \ref{app:B} and  \ref{app:C};  here we collect the results.
The expansion contains no cubic terms. The two-loop graphs are therefore obtained by Wick-contracting the fields within a single quartic vertex:
\be
\Gamma_2=\frac1{\mathrm T_2}\,f_2\ ,\qquad
f_2=\langle S_4\rangle=V\big(f_{4b}+f_{2b2f}+f_{4f}\big)\ ,
\la{511}
\ee
where  $f_{4b}$, $f_{2b2f}$, $f_{4f}$ are the coincident-point
expectation values of the three vertices.

The bosonic vertex follows from expanding the colume and Wess--Zumino terms \rf{299}  and it reads
\al{
\mathcal L_{4b}=&{}c_1(X^2)^2+c_2\,X^2z^\mu\bar z_\mu+c_3\,(z^\mu\bar z_\mu)^2
+\frac{1}{\qq }\,X^2\cX-\frac12\,z^\mu\bar z_\mu\,\cX
+\frac{\vk-1}{\qq}\,z^\mu\bar z_\mu\,\cZ+\frac{1-\vk}{2\qq}\,\J_m\J^m\nonumber\\
&+\frac18\cX^2-\frac14\cX_{mn}\cX^{mn}+\frac12\cZ^2-\cZ_{mn}\cZ^{mn}+\frac12\cX\cZ-\cX_{mn}\cZ^{mn}+\frac{\sigma(\vk+3)}{2\qq}\,\frac{\Omega_X}{\sqrt g}-\frac{4\vk}{\qq}\,\frac{\Omega_z}{\sqrt g}\ ,\la{512}
}
with the coefficients $c_{1,2,3}$ given in \rf{b12} and $\Omega_{X,z}$ in \rf{c12},\rf{c13}. The first line contains the potential and the
two-derivative terms, which come from the dependence of the background metric and of the three-form
on the transverse coordinates. The second line is the  quartic term of the volume part 
and the Wess--Zumino contributions $\Omega_X$ and $\Omega_z$,
which are cubic in derivatives.

The fermionic vertices follow from the $\theta$-expansion of the eleven-dimensional supervielbein
and three-form~\cite{Tsimpis:2004gq} to order $\theta^4 $(appendix \ref{app:C}). In terms of the bilinears
\be
\Psi_S=(\bar \vt_S\vt_S)\ ,\qquad K^a{}_b=\sum_S(\bar\vt_S\Gamma^a\mathscr D_b\vt_S)\ ,\qquad K=K^a{}_a\ ,\qquad
K_S=(\bar\vt_S\Gamma^a\mathscr D_a\vt_S)\ ,\quad S\in\{N,C\}\ ,
\ee
the four-fermion vertex can be brought to the form
\al{
\mathcal L_{4f}={}&\frac1{16}\Big[K^2-K^a{}_bK^b{}_a\Big]
+\tfrac{i(15+7\varkappa)}{144\,\qq}\sum_S\eta_S\,\Psi_SK_S\nonumber\\
&-\frac{i}{16}\sum_S\eta_S\sum_{A=5}^7\big(\bar\vartheta_S\Gamma_{4A}\mathscr D_a\vartheta_S\big)\big(\bar\vartheta_S\Gamma^a\Gamma_{4A}\vartheta_S\big)
+\tfrac{\varkappa(\varkappa+3)}{12\,\qq^2}\,\big(\Psi_C-\Psi_N\big)^2\ ,
\la{514}
}
The first term is the quartic term of the volume part of the action, in which the induced metric is
shifted by the fermion bilinear $K_{ab}$. The second and third terms come from the flux
dependence of the $\theta^3$ component of the supervielbein and of the three-form. The last term collects    contributions of the gravitino curvature \rf{d12}, which vanishes in the undeformed background.
 
The mixed vertex is obtained by expanding the quadratic in fermion action  \rf{d22} to second order in the bosonic fluctuations.   Up to terms that couple $\vt_C$ to $\vt_N$, which multiply the bilinears $X^rz^\mu$ and do not contribute at two loops, the result is
\al{
\mathcal L_{2b2f}\simeq&\frac14\sum_{S}\Big\{
\Big[\tfrac{4\varkappa}{3\,\qq^2}\,X^2-\tfrac{4(\varkappa^2+2\varkappa+3)}{3\,\qq^2}\,z^\mu\bar z_\mu
+\tfrac12\mathcal X+\mathcal Z\Big]\big(\bar\vartheta_S\Gamma^a\mathscr D_a\vartheta_S\big)
-\big(\mathcal X_{ab}+2\mathcal Z_{ab}\big)\big(\bar\vartheta_S\Gamma^a\mathscr D^b\vartheta_S\big)
 \la{515}\\
&+\eta_S\Big[\nu'_X\,X^2+\nu'_z\,z^\mu\bar z_\mu
-\tfrac{i(3+2\varkappa)}{3\,\qq}\,\mathcal X+\tfrac{i(3+5\varkappa)}{3\,\qq}\,\mathcal Z\Big]\Psi_S
-\tfrac{2}{\qq}\,X^r\partial_aX^s\,\big(\bar\vartheta_S\Gamma^a\Gamma_{rs}\vartheta_S\big)
+\tfrac{1-\varkappa}{\qq}\,\big(\bar\vartheta_S\Gamma^a\mathcal C^S_a\vartheta_S\big)
\nonumber\\
&+\frac{i\sigma}{2}\,\epsilon^{abc}\Big[\partial_bX^r\partial_cX^s\,
\Big(\bar\vartheta_S\Gamma_{rs}\big(\mathscr D_a-\tfrac{2i(3+2\varkappa)}{3\,\qq}\,\eta_S\Gamma_a\big)\vartheta_S\Big)
+\Big(\bar\vartheta_S\,\mathcal F^S_{bc}\big(\mathscr D_a+\tfrac{i(3+5\varkappa)}{3\,\qq}\,\eta_S\Gamma_a\big)\vartheta_S\Big)\Big]\Big\}\ ,\nonumber
}
and $\mathcal F^S_{bc}$, $\mathcal C^S_a$ are the bilinears in $D_bz^\mu D_cz^\nu$ and $z^\mu D_az^\nu$
contracted with $\Gamma_{45}$, $\Gamma_{46}$, $\Gamma_{47}$  in \rf{d32}. 
 The
  coefficients $\nu'_X$, $\nu'_z$ are determined by the second-order expansion of the four-form
  flux.
The third line comes from the Wess--Zumino term and from the rotation of the
  $\kappa$-symmetry projector.  The last line couples the fermions to the normal-bundle currents. It originates from the
  second-order terms in the normal components of the spin connection. For $\vk=0$, the quartic vertices \rf{512}, \rf{514} and \rf{515} then reduce to those
of~\cite{Tseytlin:2026dhy}.  For $\vk\neq0$ the deformation modifies the vertices. It introduces $\vk$ dependence of coefficients of the
terms already present at $\vk=0$; this is seen in the terms
$z^\mu\bar z_\mu\cZ$ and $\J_m\J^m$. It generates new couplings for the AdS$_4$
fluctuations, e.g. the  $c_1$, $c_2$ terms in \rf{512} and the term $X^2(\vt_S\Gamma^a\mathscr D_a\vt_S)$ in \rf{515}.
Finally, it adds   the Wess--Zumino type $\Omega_z$ term as in \rf{512} and the gravitino-curvature dependent terms as in \rf{514}.

\subsubsection*{Bosonic vertices}

Applying the Wick contractions \rf{051}-\rf{53}, \rf{f1}-\rf{f6} to the quartic  action \rf{512} gives 
\al{
 f_{4b}=&24\,c_1 G_X^2+8\, c_2\, G_X G_z+6\, c_3\,G_z^2+
 \frac{16}{\qq} G_X T_X-4\,G_z T_X+\frac{4(\varkappa-1)}{\qq} G_z T_z\nonumber \\&\qquad+\frac{2(1-\varkappa)}{\qq} G_z T_z+T_X^2+T_z^2+4 \,T_X T_z-4 \operatorname{tr}\left(S_X+S_z\right)^2+\frac{16\vk}{\qq}G_{z,3}^2\ .\la{57}
}
The term $\tr(S_X+S_z)$ can be written in terms of  trace terms $T_X, T_z$ plus an anisotropic term $\Delta$
\be
S_X+S_z=\operatorname{diag}\left(\tfrac{T}{3}-\tfrac{\Delta}{2}, \tfrac{T}{3}-\tfrac{\Delta}{2}, \tfrac{T}{3}+\Delta\right),\qquad \operatorname{tr}\left(S_X+S_z\right)^2=\tfrac{T^2}{3}+\tfrac{3}{2} \Delta^2 \ ,\quad T=T_X+T_z\ .
\ee
where the anisotropic term has the expression 
\be
\Delta=G_{X,33}+G_{z,33}-\tfrac 13T\ .
\ee
The bosonic 2-loop contribution to free energy in \rf{57} can be further simplified using the equation of motion property \rf{56} to replace $T_\alpha$ with $G_\alpha$ assuming the regularisation $\delta(0)=0$. With cancellation between terms, we find 
\al{
f_{4b}=-6 \Delta^2-\frac{16\vk(\vk+3)}{3\,\qq^4}\,Q^2+\frac{16\vk}{\qq}\,G_{z,3}^2  \ ,\qquad Q\equiv 2G_X+(1-\vk)G_z\ .\la{520}
}
The bosonic contribution $f_{4b}$ is nonzero on its own. The anisotropy term arises because the $\mathbb{Z}_k$ quotient acts along
the Hopf fibre and breaks the isotropy of $S^3$. It measures the difference between its fibre and transverse components,
summed over the $X$ and $z$ fluctuations. The anisotropy term  is already
present in the undeformed background.

We now consider the undeformed limit. The second and third terms in $f_{4b}$ contain simple poles at $\vk=0$. For $k>2$, the singular part of $G_X$ comes from the $(n,\ell)=(0,0)$ mode in the mode expansion of the $G_X$ Green's function  in \rf{455}.  The singular part of $G_z$ comes from
the $(n,\ell)=(0,1)$ mode, whose Hopf weight is $\lambda_z=1$. The remaining modes have no poles at $\vk=0$. We call the modes responsible for the $1/\vk$ behaviour the light modes. Their contributions to the Green's functions are
\be
G_X^{\rm light}=\frac{1}{VM_X^2}
 =\frac{(1+\varkappa)^2}{4V\varkappa},
\qquad
G_z^{\rm light}
 =\frac{2}{V(3+M_z^2)}
 =\frac{(1+\varkappa)^2}
        {2V\varkappa(\varkappa+2)}.
\ee
In the undeformed limit, these correspond to the contribution from the zero modes.  We can isolate the $\varkappa=0$ poles   as $ Q=\frac{3}{4V\varkappa}+O(1)$.
Although $Q^2$ and $G_{z,3}^2$ each have a double pole, their
coefficients in $f_{4b}$ are proportional to $\varkappa$.
Consequently,
\be
-\frac{16\varkappa(\varkappa+3)}{3(1+\varkappa)^4}Q^2=-\frac{9}{V^2\varkappa}+O(1),\qquad
\frac{16\varkappa}{1+\varkappa}G_{z,3}^2=\frac{1}{V^2\varkappa}+O(1).
\ee
At the limit $\vk\to0$, the non-anisotropic terms in $f_{4b}$  therefore have the combined residue
$-8/V^2$:
\be
f_{4b}=-6\Delta_0^2-\frac{8}{V^2\varkappa}+O(1)\ , \qquad \Delta_0=\lim_{\vk\to 0}\Delta\ .\la{5133}
\ee

 $\Delta_0$ is nevertheless regular; the contribution of a mode with
angular momentum $\ell$ and Hopf weight $\lambda$ to $\Delta=\Delta_X+\Delta_z$ is\footnote{Note that the $\vk$ dependence enter through the mass term $M_\alpha(\vk)$. The light modes are the modes labelled at special  $\ell$ and $\lambda$ such that the denominator contains a $1/\vk$ dependence.  }
\al{&
\Delta=\Delta_X+\Delta_z\ ,\qquad\qquad\Delta_\alpha
=\sum_{n\in\mathbb Z}
\sum_{\substack{\ell\geq|\lambda_\alpha|\\ \ell\equiv\lambda_\alpha\;(\mathrm{mod}\;2)}}
\frac{\ell+1}{V}\,
\frac{\lambda_\alpha^2-\frac13\ell(\ell+2)}
     {\ell(\ell+2)+M_\alpha^2}\ ,
\qquad
}
The  light $X$ mode has $(\ell,\lambda)=(0,0)$, for which the numerator
vanishes. The light $z$ modes have $\ell=1$ and $|\lambda|=1$, for which
$\lambda^2-\ell(\ell+2)/3=1-1=0$. $\Delta$ has a finite undeformed limit, which can be equivalently obtained by starting with the zero-mode removed undeformed propagator in \cite{Tseytlin:2026dhy}.

 \subsubsection*{Four-fermion contribution}

We denote the
 four terms in \rf{514} by $f_{V}$, $f_{\Psi K}$, $f_{\rm flux}$, and
$f_{\rm curv}$, respectively. The contractions use
\rf{e25}-\rf{e28} and the coincident propagators in \rf{58}.
In particular, \rf{e25} and \rf{f20} give
\be
\langle K^a{}_b\rangle
 =\operatorname{diag}(4,4,-8)(p_C+p_N)\ ,\qquad
\langle K\rangle=\langle K_S\rangle=0\ ,\qquad
\langle\Psi_S\rangle=8i\,s_S\ .
\la{522}
\ee
We separate each four-fermion Wick contraction into disconnected,
exchange, and crossed parts\footnote{The Wick contraction of a product of two bilinears   has three terms, see \rf{e28},
corresponding to the three ways of pairing the four fermions. In the \emph{disconnected} part
each bilinear is contracted with itself, giving the product of two traces
$\tr(\mathcal M_1S_{\mu\circ})\tr(\mathcal M_2S_{\nu\circ})$. In the \emph{exchange} part
$\theta$ of each bilinear is contracted with $\bar\theta$ of the other, giving the single trace
$-\tr(\mathcal M_1S_{\mu\circ}\mathcal M_2S_{\nu\circ})$. In the \emph{crossed} part the two
$\theta$'s are contracted with each other and so are the two $\bar\theta$'s, which is possible
because $\theta$ is Majorana; this gives $-\tr(\mathcal M_1^cG_\theta\mathcal M_2S_{\nu\mu})$,
where both derivatives act on the same propagator.}.
For the  volume part  vertex, the disconnected part is
\be
\frac1{16}\left[
 \langle K^a{}_a\rangle^2
 -\langle K^a{}_b\rangle\langle K^b{}_a\rangle
\right]
=-6(p_C+p_N)^2\ .
\ee
In the exchange pairing, the contribution from $K^2$ vanishes by $E_\theta=\Gamma^aG_{\theta,a}=0$. The remaining trace evaluates to $\sum_{a,b}\operatorname{tr} (\Gamma_aG_{\theta,b}\Gamma_bG_{\theta,a})=32q_C^2$.
The crossed contributions from $K^2$ and $K^a{}_bK^b{}_a$ combine into
\be
-\frac1{16}\sum_{a,b}\operatorname{tr}
 \big[\Gamma_aG_\theta\Gamma_b
       (\mathcal S_{ab}-\mathcal S_{ba})\big]\ .
\ee
Only the antisymmetric part of the second-derivative propagator is therefore needed; it is given in \rf{f21}. Combining the three pairings yields
\be
f_{V} =-6(p_C+p_N)^2+2q_C^2+2v_Cq_C -4\varrho(s_C^2+s_N^2)+\frac43\varrho v_C^2\ .
\ee
Every contraction of the $\Psi K$ vertex contains
$\langle K_S\rangle$ or $E_\theta$ which vanish and hence
\be
f_{\Psi K}=0\ .
\ee
For the flux vertex, the only nonzero disconnected contribution is $\langle\bar\theta_C\Gamma_{45}\mathscr D_3\theta_C\rangle
 \langle\bar\theta_C\Gamma_3\Gamma_{45}\theta_C\rangle  =(8i q_C)(8v_C)$. In the exchange and crossed pairings, the $s_Sp_S$ terms cancel after
summing over $a=1,2,3$, with weights $(-1,-1,2)$. The remaining
$v_Cq_C$ terms give $16i v_Cq_C$ in each pairing
\be
f_{\rm flux}=-\frac{i}{16}(96i v_Cq_C)=6v_Cq_C\ .
\ee
Finally, the curvature vertex gives
\be
f_{\rm curv}=-16\varrho(s_C-s_N)^2+4\varrho(s_C^2+s_N^2)+4\varrho v_C^2\ .
\ee
Adding the four vertices, the terms proportional to
$s_C^2+s_N^2$ cancel:
\be
f_{4f} =-6(p_C+p_N)^2+8v_Cq_C+2q_C^2 -16\varrho(s_C-s_N)^2  +\frac{16}{3}\varrho v_C^2\ .
\la{532}
\ee
The properties obtained from \rf{59}, \rf{55}, and \rf{56} identify the following 
\be
p_C+p_N=\Delta\ ,\qquad s_C-s_N=-\frac{Q}{\qq}\ ,\qquad Q=2G_X+(1-\varkappa)G_z\ ,
\la{533}
\ee
which reduce the expression in \rf{532} to 
\be
f_{4f}
=-6\Delta^2 -\frac{16\varkappa(\varkappa+3)}{3\qq^4}Q^2 +\frac{16\varkappa}{\qq}G_{z,3}^2 =f_{4b}\ .
\la{534}
\ee
The four-fermion contribution to the free energy therefore equals the four-boson contribution.

The separate terms in $f_{4f}$ retain the origin of the quartic vertex: the volume part contribution, its coupling to the Wess--Zumino sector, and the gravitino-curvature contribution. Their individual contractions are not proportional to the bosonic result. The curvature vertex is essential for cancelling the terms proportional to $s_C^2+s_N^2$ in the sum. The reduction to the compact expression \rf{532} uses both the $\kappa$-gauge projector and the Fierz identities within the $C$ and $N$ fermion sectors. The equality $f_{4f}=f_{4b}$ holds for the regulated contributions. It may reflect the residual supersymmetry pairing the bosonic and fermionic vertices; investigating this possibility would be interesting.

\subsubsection*{Mixed terms }
The mixed vertex \rf{515} is bilinear in both the bosons and the fermions, so its expectation value is a product of bosonic and fermionic coincident functions. Several terms vanish upon Wick contraction. In particular, terms antisymmetric in the indices of $X$ vanish: $X^r\partial_aX^s\,\Gamma_{rs}$ and
$\epsilon^{abc}\partial_bX^r\partial_cX^s\,\Gamma_{rs}$. In $\mathcal F^S_{bc}$ and $\mathcal C^S_a$ of \rf{d32} only the terms with $\Gamma_{45}$ survive, by $\langle z^\mu z^\nu\rangle=0$ and $\langle z^1\bar z_2\rangle=0$.
The first term of \rf{515} has its expectation value dropped out, because
$\langle\bar\theta_S\Gamma^a\mathscr D_a\theta_S\rangle=0$. For the second term, we write $\langle\mathcal X_{ab}+2\mathcal Z_{ab}\rangle=-\lambda_a\,\delta_{ab}$, the contraction gives 
\be
\frac14\sum_S\sum_a\lambda_a\,\langle\bar\theta_S\Gamma^a\mathscr D_a\theta_S\rangle=2(\lambda_1-\lambda_3)(p_C+p_N)=12\,\Delta\,(p_C+p_N)\ ,
\ee 
In the third term with $\Psi_S$ we use \rf{56} to write the bosonic factor as
\be
\mu'\equiv\Big\langle\nu'_X\,X^2+\nu'_z\,z^\mu\bar z_\mu
-\tfrac{i(3+2\varkappa)}{3\,\qq}\,\mathcal X+\tfrac{i(3+5\varkappa)}{3\,\qq}\,\mathcal Z\Big\rangle
=\frac{16i\,\vk(\vk+3)}{3\,\qq^3}\,Q\ ,
\ee
Applying \rf{522} and $\eta_C=-\eta_N=1$, this term gives
\be
\frac14\,\mu'\sum_S\eta_S\langle\Psi_S\rangle=-\frac{32\,\vk(\vk+3)}{3\,\qq^3}\,Q\,(s_C-s_N)\ .
\ee
The remaining terms contain the one-derivative function \rf{52} and the antisymmetric part of \rf{53}. The two complex scalars $z^1$, $z^2$ of \rf{d32} give
\be
\langle\mathcal C^C_a\rangle=-4G_{z,3}\,\delta_{a3}\,\Gamma_{45}\ ,\qquad
\epsilon^{abc}\langle\mathcal F^C_{bc}\rangle=8G_{z,3}\,\delta_{a3}\,\Gamma_{45}\ ,\qquad
\langle\mathcal C^N_a\rangle=\langle\mathcal F^N_{[bc]}\rangle=0\ .
\ee
The two terms combine into
\be
-G_{z,3}\Big[i\,\langle\bar\theta_C\Gamma_{45}\mathscr D_3\theta_C\rangle-\frac{8\vk}{3\,\qq}\,\langle\bar\theta_C\Gamma_{45}\Gamma_3\theta_C\rangle\Big]
=G_{z,3}\Big[8\,q_C+\frac{64\vk}{3\,\qq}\,v_C\Big]\ ,
\ee
where we used $\langle\bar\theta_C\Gamma_{45}\mathscr D_3\theta_C\rangle=8i\,q_C$ and
$\langle\bar\theta_C\Gamma_{45}\Gamma_3\theta_C\rangle=8\,v_C$. The mixed contribution is therefore
\be
f_{2b2f}=12\,\Delta\,(p_C+p_N)-\frac{32\,\vk(\vk+3)}{3\,\qq^3}\,Q\,(s_C-s_N)+G_{z,3}\Big[8\,q_C+\frac{64\vk}{3\,\qq}\,v_C\Big]\ .
\la{537}
\ee
Inserting properties in \rf{59}, equation \rf{537}  rewrites in terms of the bosonic propagators
\be
f_{2b2f}=12\,\Delta^2+\frac{32\vk(\vk+3)}{3\,\qq^4}\,Q^2-\frac{32\vk}{\qq}\,G_{z,3}^2=-2f_{4b}\ .
\la{538}
\ee
\subsubsection*{Total two-loop free energy}
Putting together equations \rf{520},\rf{534} and \rf{538}, the two-loop free energy is 
\be
f_{4f}=f_{4b}\ ,\qquad f_{2b2f}=-2\,f_{4b}\ ,\qquad
f_2=V\big(f_{4b}+f_{2b2f}+f_{4f}\big)=0\ .
\ee
The two-loop correction vanishes for all $\vk\in(0,1)$ and $k>2$. None of the three contributions vanishes
separately: the bosonic term $f_{4b}$ is non-zero for generic $k$ and $\vk$, and it
is cancelled only by the combined effect of the mixed and four-fermion graphs. The cancellation reflects the supersymmetry preserved by the brane, which can also be seen in the  identities between bosonic and fermionic coincident propagators \rf{59}.

 The undeformed case was considered in  \cite{Tseytlin:2026dhy}, where the
quartic-vertex contribution is combined with the Jacobian of the collective
coordinates. The vanishing of the $T_2^{-1}$ term relies on an assumption about
the supersymmetric measure on the moduli space. 
For $\vk\in(0,1)$, the bosonic and fermionic zero modes are lifted by the deformation. 

The   anisotropy has a common origin in the two calculations. For $k>2$, the $\mathbb Z_k$ quotient distinguishes the Hopf-fibre direction from the two transverse directions. In both cases, the bosonic and fermionic anisotropy parameters obey $\Delta_{\rm B}=\Delta_{\rm F}$. Their contributions to the three quartic sectors have the form
\begin{equation}
 -6\Delta_{\rm B}^2,\qquad+12\Delta_{\rm B}\Delta_{\rm F},\qquad -6\Delta_{\rm F}^2 .
 \label{5333}
\end{equation}
They therefore cancel in the sum.

We then consider the remaining terms in \rf{520},\rf{534} and \rf{538} which depend on the propagators. In the undeformed calculation  \cite{Tseytlin:2026dhy}, the twelve bosonic and twelve fermionic zero modes are separated from the quantum fluctuations.
The propagators are  then defined as the inverses of the quadratic operators  on the subspace orthogonal to the zero modes.  Consequently,   assuming the regularisation $\delta(0)=0$, the coincident equations of motion contain nonzero projector terms. Summing the three quartic
sectors gives non-zero result
\begin{equation}
 \big\langle {\cal L}_4\big\rangle_{\perp}
 =-\frac{2}{3V}\bigl(28G_x+13G_y\bigr)
   +\frac{5}{3V^2}.
 \label{5334}
\end{equation}
Its structure  reflects the separation of zero modes from the propagating fluctuations. The quantities $G_x$
and $G_y$ are coincident Green's functions with their zero modes removed, while the factors of $V^{-1}$ arise from the coincident
zero-mode projectors in the Green's-function equations of motion.

The undeformed calculation requires the Jacobian associated with separating the bosonic and fermionic collective coordinates
from the non-zero-mode fluctuations. In the prescription of \cite{Tseytlin:2026dhy}, this Jacobian $\mathcal J$ contributes at the same
order as the quartic vertices. At the saddle the two-loop coefficient is then
\begin{equation}
 f_{2}^{\rm undeformed}
 =\big\langle S_4\big\rangle_{\perp}
  -\big\langle{\cal J}\big\rangle=0 .
 \label{5335}
\end{equation}
The cancellation in the undeformed calculation involves both the fluctuation vertices and the collective-coordinate measure.

In the mass-deformed background, the quadratic operators have no zero modes for $\varkappa\in(0,1)$. The full propagators are used, and their coincident equations of motion do not contain the projector terms.    The remaining deformation-dependent terms cancel with the same relative coefficients, as follows from \rf{520}, \rf{532} and \rf{538}. In the limit $\varkappa\to0$, the modes lifted by the deformation become zero modes, and the full propagators develop poles, see \rf{5133}. Nevertheless, the anisotropy
parameter $\Delta$ has a finite undeformed limit.

\section{Discussion}
\label{sec:dis}

We have studied the semiclassical expansion of the M2-brane path integral around the $S^3/\mathbb{Z}_k$ instanton in the eleven-dimensional
background dual to ABJM theory on $S^3$ with an $SO(4)\times SO(4)$ invariant deformation. The one-loop determinant reproduces the
prefactor of the corresponding instanton term in the field theory grand potential, and the two-loop correction vanishes.  

Our results can be compared with gauge theory in the grand-canonical ensemble~\cite{Gautason:2025plx,Bobev:2026gir}. The classical action and one-loop determinant agree with the gauge-theory result \cite{Nosaka:2024gle} and with the equivariant-localisation result
of \cite{BenettiGenolini:2026gjn}. The two-loop correction vanishes, providing further evidence for the grand-canonical ensemble interpretation \cite{Gautason:2025plx,vanMuiden:2026nsp,Bobev:2026gir}. The bosonic, mixed, and four-fermion graphs are separately nonzero but cancel in the sum.

Our fluctuation analysis gives a direct semiclassical treatment of one isolated M2-brane saddle in the mass-deformed background. The result for the second diagonal sector follows by the discrete transformation relating the two embeddings; its zero- and negative-mode structure deserves an independent analysis. The mixed worldsheet-instanton sectors remain less understood. Establishing their proposed M2-brane embeddings, including their collective coordinates and one-loop determinants, would allow us to account for the complete world-sheet one-instanton expression on the field-theory side.

The deformation also offers a way to study the zero modes of the undeformed instanton through a controlled limiting problem. Although the complete two-loop correction vanishes, individual diagrams develop poles as $\varkappa\to0$, so that the small-deformation and semiclassical limits cannot be interchanged graph by graph. Finally, extending the world-volume analysis to the mixed sectors and to more general mass or squashing deformations would provide further tests of the relation between semiclassical M2-brane calculations and localization result.

\section*{Acknowledgements}
We thank A. Tseytlin for many  discussions,
guidance and support throughout this work. We also thank J. van Muiden for
helpful discussions and comments. This work was supported by STFC grant ST/X000575/1. Some computations in this manuscript were assisted by AI models.

\appendix 

\section{Worldvolume coordinates}
\la{s:wv}
\def\e{\mathrm e}
The unit $S^3/\mathbb Z_k$ metric \rf{32} takes the Hopf form in the coordinates $(\theta,\varphi,s)$,
\be
\theta=\tfrac \pi 2-2\xi^1\ ,\qquad \varphi=2\xi^2\ ,\qquad s=k(\xi^3-\xi^2)\ ,
\ee
with $s\sim s+2\pi$,
\be
ds^2=\frac14\big(d\theta ^2+\sin^2\theta\,d\varphi^2\big)
+\frac1{k^2}\big(ds+k\mathcal A\big)^2\ ,\qquad \mathcal A=\tfrac 12(1-\cos\theta)\,d\varphi\ .
\la{255}
\ee
The base is an $S^2$ of radius $\frac12$ and $\mathcal A$ is the monopole potential.
With the complex coordinate $w=\tan\frac\theta2\,e^{i\varphi}$ on the base, we define the frame
\def\e{\mathrm e}
\al{&
\e^1+i \e^2 =-e^{2is/k}u^{-1}dw\ ,\quad \e^1 -i \e^2 =-e^{-2is/k}u^{-1}d\bar w\ ,\quad \e^3 =-\big(k^{-1}ds+\mathcal A\big)\ , \quad u=1+w\bar w\ ,\\
&\e_1-i \e_2=-e^{-2is/k}(2u\partial_w+i k\bar w \partial_s)\ ,\quad\ \e_1+i \e_2 =-e^{2is/k}(2u\partial_{\bar w}-i k w\partial_s )\ ,\quad \e_3=-k\partial_s\ .
}
where $\mathcal A=\frac i2u^{-1}(w\,d\bar w-\bar w\,dw)$.  The metric is written as  \def\i{\mathrm i}
\al{
ds^2 =
\frac{dw\,d\bar w}{(1+|w|^2)^2}
+\frac1{k^2}(ds+k\mathcal A)^2\ ,\qquad \mathcal A=\frac i 2 \frac{wd\bar w -\bar w dw}{1+w\bar w}\ .
}
The frames and coframes  satisfy
\be
d\e^{a}=-\epsilon_{abc}\,\e^{b}\wedge \e^c\ , \qquad [\e_a,\e_b]=2\epsilon_{abc}\,\e_c\ .
\ee
The fluctuations $X^i$ are neutral, while $z^\mu$ couple to the connection of the normal bundle,
$D_mz^\mu=(\partial_m+i\partial_m\xi^3)z^\mu$ with $\xi^3=\frac sk+\frac\varphi2$. Their frame derivatives are
\be
\nabla_aX^i=\e_a{}^m\partial_mX^i\ ,\qquad \nabla_az^\mu=\e_a{}^mD_mz^\mu\ ,\qquad
\nabla_3X^i=-k\partial_sX^i\ ,\qquad \nabla_3z^\mu=-(k\partial_s+i)z^\mu\ .
\ee

 \section{Bosonic action}
\la{app:B}
Consider 
$\psi_1=\psi_2=0$ and  the static gauge on the $S^3_1$
coordinates $\phi_1=\xi_1$, $\phi_2=\xi_2$, and $\phi_3=\xi_3$;
the eight bosonic fluctuations consist of four transverse
coordinates $X^i$, $i=1,\ldots,4$, in EAdS$_4$, and four
transverse coordinates associated with $u$ and $S_2^3$.
The four EAdS$_4$ fluctuations are described using the Cartesian metric
\be
 \mathrm{d}s_{\mathrm{EAdS}_4}^2=\frac{\mathrm{d}X^i\mathrm{d}X^i}{\left(1-\frac14X^2\right)^2},
 \qquad X^2\equiv X^iX^i .
\ee
For the transverse coordinates associated with $u$ and $S_2^3$, we introduce two
 coordinates,
\al{
 Z^1(\psi) &= \sin u\, \cos\left(\psi_1+\frac{\pi}{4}\right) e^{i(\psi_3+\psi_2)}\ , \quad 
 Z^2 (\psi)= \sin u\,\sin\left(\psi_1+\frac{\pi}{4}\right)e^{i(\psi_3-\psi_2)}\ ,\quad  Z^\mu\bar Z_\mu=\sin^2u\ ,
 \label{38}
}
with $\mu=1,2$. At the classical embedding, we choose $\psi_3=\xi_3$, it is useful to write
\be
 Z^\mu=e^{i\xi_3}z^\mu(\xi)\ ,\qquad \mathrm{d}Z^\mu=e^{i\xi_3}Dz^\mu,
 \qquad Dz^\mu=\left(\mathrm{d}+i\,\mathrm{d}\xi_3\right)z^\mu .\la{B3}
\ee
where $z^\mu$ encodes the  two complex transverse fluctuations and $z^\mu=0$ at the saddle. 
In terms of these regular coordinates, the internal metric is
\begin{align}
 \mathrm{d}s_7^2
 ={}&
 4Y_1^{-1}(1-z\bar z)\,
 \mathrm{d}s_{S_1^3}^2
 +4Y_2^{-1}Dz^\mu D\bar z_\mu+
 \frac{
  1-\varkappa\left(1-\frac14X^2\right)
 }{
  (1-z\bar z)Y_2
 }
 \left(
  z^\mu D\bar z_\mu+\bar z_\mu Dz^\mu
 \right)^2 \ ,
\end{align}
where we denote $ z\bar z\equiv z^\mu\bar z_\mu$. 
Introducing the following notation
\al{&
\mathcal X_{mn}\equiv\partial_mX^i\partial_nX^i\ ,
\qquad
\mathcal Z_{mn}\equiv D_{(m}z^\mu D_{n)}\bar z_\mu\ ,
\qquad
\mathcal J_m\equiv
z^\mu D_m\bar z_\mu+\bar z_\mu D_mz^\mu\ ,
\qquad\\
&
\mathcal X\equiv\mathcal X_m{}^m\ ,
\quad\quad\quad\quad\quad
\mathcal Z\equiv\mathcal Z_m{}^m \ ,\la{235}
}
the induced world-volume metric with fluctuation is 
\begin{align}
 h_{mn}=&\frac{R^2}{4}(Y_1Y_2)^{1/3}
 \Big[ 4Y_1^{-1}(1-z\bar z)g_{mn}+\tfrac{\mathcal X_{mn}}{(1-\tfrac14X^2)^2}+4Y_2^{-1}\mathcal Z_{mn}
 +\tfrac{ 1-\varkappa(1-\frac14X^2)}{ (1-z\bar z)Y_2 }\mathcal J_m\mathcal J_n\Big] \ , 
\end{align}
The action expanded up to quartic terms is 
\al{
S_B= S_B^{(0)}+S_B^{(2)}+S_B^{(4)}+...
}
with each of the terms in expansion  
\al{&
S_B^{(0)}
=V\,\mathrm T_2(1+m\sigma\varkappa)\ ,\quad
S_B^{(2)}=\int d^3\xi\sqrt g\Big[
\tfrac12\partial_mX^a\partial^mX^a
+D_mz^\mu D^m\bar z_\mu+ \tfrac 12M_X^2X^2
+ M_z^2z^\mu\bar z_\mu
\Big]\ ,\\
&
S_B^{(4)}
=\frac1{\mathrm T_2}\int d^3\xi\sqrt g\,\Big[
c_1(X^2)^2
+c_2
X^2z^\mu\bar z_\mu
+c_3(z^\mu\bar z_\mu)^2  +\tfrac{1}{1+\varkappa}X^2\mathcal X
-\tfrac12z^\mu\bar z_\mu\,\mathcal X
+\tfrac{\varkappa-1}{1+\varkappa}
z^\mu\bar z_\mu\,\mathcal Z
\nonumber\\
&\qquad\qquad\qquad\qquad+\tfrac{1-\varkappa}{2(1+\varkappa)}
\mathcal J_m\mathcal J^m+\tfrac18\mathcal X^2
-\tfrac14\mathcal X_{mn}\mathcal X^{mn}
+\tfrac12\mathcal Z^2
-\mathcal Z_{mn}\mathcal Z^{mn}
+\tfrac12\mathcal X\mathcal Z
-\mathcal X_{mn}\mathcal Z^{mn}
\Big]\nonumber\\
&\qquad \qquad \qquad\qquad
+\tfrac{\sigma(\varkappa+3)}
{2(1+\varkappa)\mathrm T_2}
\int d^3\xi\,\Omega_X
+\tfrac{4m\sigma\varkappa}
{(1+\varkappa)\mathrm T_2}
\int d^3\xi\,\Omega_z .\la{358}
}
The masses and the coefficients are
\al{&
M_X^2=\frac{2(1-m\sigma)\varkappa}{(1+\varkappa)^2}\ ,\qquad   M_z^2=-\frac{(1+2m\sigma)\varkappa(\varkappa+2)+3}
{(1+\varkappa)^2}\ ,
\\
&
c_1=\frac{\varkappa^2(1-m\sigma)}{(1+\varkappa)^4}\ ,\qquad c_2=-\frac{4\varkappa(1-m\sigma)}{(1+\varkappa)^4}\ ,\qquad c_3=-\frac{\varkappa^4-6\varkappa^2-8m\sigma\varkappa-3}
{2(1+\varkappa)^4}\ . \la{b12}
}
$\Omega_{X,z}$ are Wess-Zumino contributions, which are written as\footnote{$\Omega_X$ is obtained with $\mathcal U\to \mathcal U+\frac 23$ which is regular at $\rho=0$.}
\al{
\Omega_X&\equiv\frac1{3!}\epsilon^{mnp}\epsilon_{ijkl}
X^i\partial_mX^j\partial_nX^k\partial_pX^l\ ,\la{c12}
\\
\Omega_z&\equiv\frac14\epsilon^{mnp}
\left(\bar z_\mu D_mz^\mu-z^\mu D_m\bar z_\mu\right)
D_nz^\nu D_p\bar z_\nu\ .
\la{c13}
}

\section{Quartic fermionic action}
\la{app:C}
The $\theta$-expansion of the eleven-dimensional supervielbein follows from \cite{Tsimpis:2004gq}.
Tangent indices are split according to the coordinate labelling
$(\phi_1,\phi_2,\phi_3,\psi_1,\psi_2,\psi_3,u,\rho,x_1,x_2,x_3)\sim(1,2,\dots,11)$:
\be
A=(a,i,r):\quad a=1,2,3\ \ (S^3_1,\ \text{world-volume}),\quad i=4,\dots,7\ \ (S^3_2,\,u),\quad r=8,\dots,11\ \ (\rho,\,S^3_x)\ .
\ee
At the saddle $u=\rho=0$, the non-zero components of the four-form field strength $F_4$ is 
\be
F_{89\,10\,11}
=-\frac{2i(3+\kappa)}{R(1+\kappa)^{2/3}}\equiv f_*\ ,\qquad \qquad 
F_{4567}
=\frac{4im\kappa}{R(1+\kappa)^{2/3}}\equiv f_I\ .
\ee
We  introduce the following gamma matrices combinations
\be
\Gamma_*\equiv\Gamma_{89\,10\,11}\ ,\qquad \Gamma_I\equiv\Gamma_{4567}\ ,\qquad 
\Gamma_{123}\Gamma_I\Gamma_*=\Gamma_1\Gamma_2...\Gamma_{11}=i\  .
\ee
On a bosonic supergravity background, the fermionic-index component of
the supervielbein contains only odd powers of $\theta$:
\al{&
E_\mu{}^{\alpha(0)}=\delta_\mu{}^\alpha\ , \quad 
E_\mu{}^{\alpha(1)}=E_\mu{}^{\alpha(3)}=0\ , \quad 
E_\mu{}^{\alpha(2)}=\frac i6\,\cP_\mu{}^\alpha\ ,\nonumber\\
&
E^{A(0)}_\mu =E^{A(2)}_\mu=E^{A(4)}_\mu=0\ ,\qquad E_{\mu}^{(1)A}=-\frac i2 \big(\Gamma^A \theta\big)_\mu\ , \qquad E_{\mu}^{(3)A}=\frac 1{24}\,\cP_\mu{} ^\beta(\Gamma^A\theta)_\beta \ .
}
where $\cP$ denote a two-fermion contribution term defined from the  four-form fluxes
\al{&\cP=f_*\,M_*+f_I\,M_I=\frac{2i}{R\,(1+\varkappa)^{2/3}}\Big[-(3+\vk)M_*+2m\vk\,M_I\Big]\ ,\\
&(M_*)_\beta{}^\alpha=6\bigl(\theta\mathcal R_{BC}{}^{89\,10\,11}\bigr)_\beta
 \bigl(\theta\Gamma^{BC}\bigr)^\alpha+24(\theta\Gamma^B)_\beta\bigl(\theta\mathcal T_B{}^{89\,10\,11}\bigr)^\alpha \ ,
\\
&(M_I)_\beta{}^\alpha=6\bigl(\theta\mathcal R_{BC}{}^{4567}\bigr)_\beta
 \bigl(\theta\Gamma^{BC}\bigr)^\alpha+
24(\theta\Gamma^B)_\beta\bigl(\theta\mathcal T_B{}^{4567}\bigr)^\alpha\  .
}
$\cT_A{}^{BCDE}$ and $\cR_{AB}{}^{CDEF}$ are the following gamma matrices combinations
\al{&
\cT_A{}^{BCDE}=-\tfrac1{36}\big(\delta_A^{[B}\Gamma^{CDE]}+\tfrac18\Gamma_A{}^{BCDE}\big)\ ,\quad 
\cR_{AB}{}^{CDEF}=\tfrac16\big(\delta_A^{[C}\delta_B^{D}\Gamma^{EF]}+\tfrac1{24}\Gamma_{AB}{}^{CDEF}\big)\ ,\\
&\cT_A\equiv\cT_A{}^{BCDE}F_{BCDE}\ ,\qquad \cR_{AB}\equiv\cR_{AB}{}^{CDEF}F_{CDEF}\ .
}
The bosonic-index component of the supervielbein are 
\begin{align}
&E_M{}^{\alpha(1)}=\frac14(\theta\Gamma^{BC})^\alpha\,\Omega_{MBC}-e_M{}^B(\theta\cT_B)^\alpha,\qquad E_M{}^{A(1)}=E_M{}^{A(3)}=0\ ,\qquad E_M{}^{\alpha(0)}=E_M{}^{\alpha(2)}=0\ ,\nonumber\\
&E_M{}^{\alpha(3)}=\frac i6\,E_M{}^{\beta(1)}\cP_\beta{}^\alpha
+\frac{i}{48}\,e_M{}^A\Big[(\theta\Gamma_AT^{(1)}_{EF})+2(\theta\Gamma_ET^{(1)}_{AF})\Big](\theta\Gamma^{EF})^\alpha
-\frac13\,e_M{}^A\,(\theta\cT_A{}^{BCEF})^\alpha\,G^{(2)}_{BCEF}.\nonumber\\&
E_M{}^{A(0)}=e_M{}^A,\qquad
E_M{}^{A(2)}=-\frac i2\,E_M{}^{\alpha(1)}(\Gamma^A\theta)_\alpha,\qquad
E_M{}^{A(4)}=-\frac i4\,E_M{}^{\alpha(3)}(\Gamma^A\theta)_\alpha \ .
\end{align}
Here $\omega_{MBC}$ is the Levi-Civita spin connection from the bosonic background and $G^{(2)}_{BCEF}$ is the $\theta^2$-component iof the 11d superspace four-form
\be
G^{(2)}_{ABCD} = 3i\bigl(\theta\,\Gamma_{[AB}\,T^{(1)}_{CD]}\bigr)\ .
\ee
The order-$\theta$ component $T^{(1)}_{AB}{}^\alpha$ is the commutator of
the supercovariant derivative  acting on $\theta$ 
\al{&
T^{(1)}_{AB}\equiv [\mathscr D_A,\mathscr D_B]\theta=\frac{\varrho_{AB}}{R^2(1+\vk)^{4/3}}\;\Gamma_{AB}\,\big(1-im\,\Gamma_{123}\big)\,\theta\  ,\la{d12}\\
&
\big(\varrho_{ab},\varrho_{ai},\varrho_{ar},\varrho_{ij},\varrho_{rs},\varrho_{ir}\big)
=\Big(\tfrac{2\vk(\vk+3)}{9},\ \tfrac{\vk^2}{9},\ -\tfrac{\vk(2\vk+3)}{9},\ -\tfrac{\vk(\vk+2)}{3},\ -\tfrac{\vk}{3},\ \tfrac{\vk(\vk+3)}{6}\Big),
}
which anishes at $\vk=0$ and are annihilated by the sixteen spinors with $im\Gamma_{123}\epsilon=\epsilon$.
In the gauge  $i\sigma\Gamma_{123}\theta=\theta$, one has $T^{(1)}_{AB}$ drops out for $m\sigma=1$ and equals
$2\varrho_{AB}\Gamma_{AB}\theta/(R^2q^{4/3})$ for $m\sigma=-1$.

The supermembrane action is written in terms of the pullback of the supervielbein onto the worldvolume.
\al{&
\Pi_m{}^A=\partial_mX^ME_M{}^A+\partial_m\theta^\mu E_\mu{}^A,\qquad
\Pi_m{}^\alpha=\partial_mX^ME_M{}^\alpha+\partial_m\theta^\mu E_\mu{}^\alpha,\qquad
C_{mnp}=P[C]_{mnp},\\
&e_m{ }^A \equiv \partial_m X^M e_M{ }^A(X), \qquad   \qquad \Gamma_m \equiv e_m{ }^A \Gamma_A,
}
These are summarised in the following.
After pullback onto the worldvolume, the derivatives acting on the fermion $\theta$ combine the bosonic and fermionic-indiced vielbein contributions to form supercovariant derivative, so that $\partial_m\theta^\alpha$ appears in the combination
\begin{equation} 
(\mathscr D_m\theta)^\alpha\equiv\Pi_m{}^{\alpha(1)}=\partial_m\theta^\alpha+E_m{}^{\alpha(1)}
=\partial_m\theta^\alpha+\tfrac14(\theta\Gamma^{BC})^\alpha\,\Omega_{mBC}-e_m{}^B(\theta\cT_B)^\alpha \ .
\end{equation}
The spinor components for at even order 
$\Pi_m{}^{\alpha(0)}=\Pi_m{}^{\alpha(2)}=0$, and
\begin{align}
\Pi_m{}^{\alpha(3)}\equiv\mathbb E_m{}^{\alpha(3)}&=\partial_m\theta^\mu E_\mu{}^{\alpha(2)}+E_m{}^{\alpha(3)}\nonumber\\
&=\frac i6(\mathscr D_m\theta)^\beta\cP_\beta{}^\alpha
+\frac{i}{48}\,e_m{}^A\Big[(\theta\Gamma_AT^{(1)}_{EF})+2(\theta\Gamma_ET^{(1)}_{AF})\Big](\theta\Gamma^{EF})^\alpha\nonumber\\
&\quad-\frac13\,e_m{}^A(\theta\cT_A{}^{BCEF})^\alpha G^{(2)}_{BCEF}\ . 
\end{align}
The first term is the flux-dependent contribution. The remaining two terms depend on $T^{(1)}_{AB}$, and hence on the supercovariant curvature. 
The bosonic-index pulled-back vielbeins are
\begin{align}
\Pi_m{}^{A(1)}&=\Pi_m{}^{A(3)}=0\ ,\qquad \Pi_m{}^{A(0)}=e_m{}^A,\label{d177}\\
\Pi_m{}^{A(2)}&=\partial_m\theta^\mu E_\mu{}^{A(1)}+E_m{}^{A(2)}
=\frac i2\,(\theta\Gamma^A\mathscr D_m\theta), \quad
\Pi_m{}^{A(4)}=\partial_m\theta^\mu E_\mu{}^{A(3)}+E_m{}^{A(4)}\nonumber
=\frac i4\,(\theta\Gamma^A\mathbb E_m{}^{(3)}). 
\end{align}
and the superspace  three-form field is 
\begin{align}
C^{(2)}_{mnp}&=\frac{3i}{2}\,\big(\theta\,\Gamma_{[mn}\mathscr D_{p]}\theta\big), \qquad
C^{(4)}_{mnp}=\frac{3i}{4}\Big[2\,e_{[m}{}^A\,\Pi_n{}^{B(2)}\big(\theta\,\Gamma_{|AB|}\mathscr D_{p]}\theta\big)
+\big(\theta\,\Gamma_{[mn}\mathbb E_{p]}{}^{(3)}\big)\Big]\ .\label{d21}
\end{align}
 Putting together \rf{d177}-\rf{d21}, the fermionic action written in terms of $\theta$ at second and fourth order are 
\begin{align}
S_{2}&=\frac{i\mathrm T_2}{2}\int\!\dd^3\xi\,\sqrt{g}\;\big(\theta\,(1-\sigma\Gamma_\kappa)\Gamma^m\mathscr D_m\theta\big)\ ,\la{d22}\\
S_{4}&=\mathrm T_2\int\!\dd^3\xi\,\sqrt{g}\,\Big\{\frac i4\big(\theta\,(1-\sigma\Gamma_\kappa)\Gamma^m\,\mathbb E_m{}^{(3)}\big)\nonumber\\
&\hspace{1.2cm}-\frac18\Big[(\theta\Gamma^A\mathscr D_m\theta)(\theta\Gamma_A\mathscr D^m\theta)-(\theta\Gamma^n\mathscr D_m\theta)(\theta\Gamma_n\mathscr D^m\theta)
+(\theta\Gamma^m\mathscr D_m\theta)^2-(\theta\Gamma^m\mathscr D_n\theta)(\theta\Gamma^n\mathscr D_m\theta)\Big]\Big\}\nonumber\\
&\quad\quad\quad\quad\quad\quad-\frac{i\sigma \mathrm T_2}{8 }\int\!\dd^3\xi\;\epsilon^{mnp}(\theta\Gamma^B\mathscr D_n\theta)(\theta\Gamma_{mB}\mathscr D_p\theta)\ ,\la{d23}
\end{align}
 Evaluating $e_m{}^A$, $\Omega$ and the flux on the classical solution for \rf{d23} gives the four-fermion
vertex; expanding them in the bosonic fluctuations in \eqref{d22} gives the mixed vertices.

We take the static gauge on $S_1^3$.
The 11d fermions satisfy the kappa projection condition 
\begin{equation}\label{D4}
i\sigma\Gamma_{123}\,\theta=\theta ,\qquad P\equiv\tfrac12\big(1+i\sigma\Gamma_{123}\big),\qquad \theta=P\theta .
\end{equation}
The fermions are further split  by the following projections 
\be
\vartheta=\vartheta_C+\vartheta_N\ ,\qquad \Gamma_*\vartheta_S=\eta_S\vartheta_S\ ,\qquad \eta_C=-\sigma\ ,\quad \eta_N=+\sigma \ .
\ee
 The gauge-fixed spinors obey
\begin{align}
&\Gamma_I\theta=-\sigma\,\Gamma_*\theta,\qquad (1-im\Gamma_{123})\theta=(1-m\sigma)\theta,\qquad
\big(\theta\,(1-\sigma\Gamma_\kappa)\mathrm M\psi\big)=2\,(\theta\mathrm M\psi), \\
&(\theta\,\Gamma_{ab}\mathrm M\psi)=-i\sigma\,\epsilon_{abc}\,(\theta\,\Gamma^c\mathrm M\psi),\qquad
(\theta\,\Gamma_{abc}\,\theta)=-i\sigma\,\epsilon_{abc}\,(\theta\theta), 
\end{align}
where $\mathrm M$ is any combination of gamma matrices. At the saddle
$\mathscr D_m\theta$ is  
\begin{equation} 
\mathscr D_a\vartheta_S=\nabla_a\vartheta_S+\eta_S c\,\Gamma_a\vartheta_S\ ,\qquad
c\equiv\frac{i\,(3-\vk)}{6\,\qq} \ ,
\end{equation}
where $\nabla_m=\partial_m+\tfrac14\omega_m{}^{ab}\Gamma_{ab}+\tfrac14\omega_m{}^{ij}\Gamma_{ij}$.
The four fermion vertices are written as 
\begin{align} 
\mathcal L_{4f}={}&-\frac14 \Big[K^2-K^a{}_bK^b{}_a\Big]
-\frac{i(15+7\vk)}{36\,\qq}\sum_{S}\eta_S\,\vartheta_S\vartheta_S\,(\vartheta_S\Gamma^a\mathscr D_a\vartheta_S)\nonumber\\
&+\frac{i}{4}\sum_{S}\eta_S\sum_{A=5}^{7}\big(\vartheta_S\Gamma_{4A}\mathscr D_a\vartheta_S\big)\big(\vartheta_S\Gamma^a\Gamma_{4A}\vartheta_S\big)
-\frac{(1-m\sigma)\,\vk(\vk+3)}{6\,\qq^2}\,\big(\vartheta_C\vartheta_C-\vartheta_N\vartheta_N\big)^2 \ .
\end{align}
The two boson two fermion quartic terms are
\al{
\mathcal L_{2b2f}\simeq&\frac i2\sum_{S}\Big\{
\Big[\tfrac{4\varkappa}{3\,\qq^2}\,X^2-\tfrac{4(\varkappa^2+2\varkappa+3)}{3\,\qq^2}\,z^\mu\bar z_\mu
+\tfrac12\mathcal X+\mathcal Z\Big]\big(\vartheta_S\Gamma^a\mathscr D_a\vartheta_S\big)
-\big(\mathcal X_{ab}+2\mathcal Z_{ab}\big)\big(\vartheta_S\Gamma^a\mathscr D^b\vartheta_S\big)
 \\
&+\eta_S\Big[\nu'_X\,X^2+\nu'_z\,z^\mu\bar z_\mu
-\tfrac{i(3+2\varkappa)}{3\,\qq}\,\mathcal X+\tfrac{i(3+5\varkappa)}{3\,\qq}\,\mathcal Z\Big]\Psi_S-\tfrac{2}{\qq}\,X^r\partial_aX^s\,\big(\vartheta_S\Gamma^a\Gamma_{rs}\vartheta_S\big)
+\tfrac{1-\varkappa}{\qq}\,\big(\vartheta_S\Gamma^a\mathcal C^S_a\vartheta_S\big)
\nonumber\\
&+\frac{i\sigma}{2}\,\epsilon^{abc}\Big[\partial_bX^r\partial_cX^s\,
\Big(\vartheta_S\Gamma_{rs}\Big(\mathscr D_a-\tfrac{2i(3+2\varkappa)}{3\,\qq}\,\eta_S\Gamma_a\Big)\vartheta_S\Big)
+\Big(\vartheta_S\,\mathcal F^S_{bc}\Big(\mathscr D_a+\tfrac{i(3+5\varkappa)}{3\,\qq}\,\eta_S\Gamma_a\Big)\vartheta_S\Big)\Big]\Big\},\nonumber
\label{c31}
}
with the $\nu_\alpha,\nu'_\alpha$ coefficients
\al{
&\nu'_X=\nu_X-\tfrac{4\varkappa}{\qq^2}\,c=\tfrac{4i\varkappa}{\qq^3}\ ,\qquad \nu'_z=\nu_z+\tfrac{4(\varkappa^2+2\varkappa+3)}{\qq^2}\,c=-\tfrac{i(\varkappa-1)^2(\varkappa+3)}{\qq^3}\ ,\\
&\nu_X=\tfrac{2i\vk\,(9-\vk)}{3\qq^3}\ ,\qquad
\nu_z=-\tfrac{i\,(\vk^3+5\vk^2 -9\vk+27)}{3\qq^3}\ .
}
and   $z$-dependent  terms  containing gamma matrices $\Gamma_{45}$, $\Gamma_{46}$ and $\Gamma_{47}$:
\al{
\mathcal F^C_{bc}={}&
2i\bigl(D_bz^1D_c\bar z^1-D_b\bar z^2D_cz^2\bigr)\Gamma_{45}+2D_bz^1D_cz^2(\Gamma_{46}+i\Gamma_{47})
+2D_b\bar z^1D_c\bar z^2(\Gamma_{46}-i\Gamma_{47}),\nonumber\\
\mathcal F^N_{bc}={}&
2i\bigl(D_bz^1D_c\bar z^1+D_b\bar z^2D_cz^2\bigr)\Gamma_{45}+2D_bz^1D_c\bar z^2(\Gamma_{46}-i\Gamma_{47})
+2D_b\bar z^1D_cz^2(\Gamma_{46}+i\Gamma_{47}),\nonumber\\
\mathcal C^C_a={}&
i\bigl(
z^1D_a\bar z^1-\bar z^1D_az^1
-\bar z^2D_az^2+z^2D_a\bar z^2
\bigr)\Gamma_{45}\nonumber\\
&+\bigl(z^1D_az^2-z^2D_az^1\bigr)
  (\Gamma_{46}+i\Gamma_{47})+\bigl(\bar z^1D_a\bar z^2-\bar z^2D_a\bar z^1\bigr)
  (\Gamma_{46}-i\Gamma_{47}),\nonumber\\
\mathcal C^N_a={}&
i\bigl(
z^1D_a\bar z^1-\bar z^1D_az^1
+\bar z^2D_az^2-z^2D_a\bar z^2
\bigr)\Gamma_{45}\nonumber \\
&+\bigl(z^1D_a\bar z^2-\bar z^2D_az^1\bigr)
  (\Gamma_{46}-i\Gamma_{47})+\bigl(\bar z^1D_az^2-z^2D_a\bar z^1\bigr)
  (\Gamma_{46}+i\Gamma_{47}).\la{d32}
}

For the two-loop computation, we make further field rescaling  $\theta\to\zeta \theta/\sqrt{\mathrm T_2}, \;\zeta^2=-i/2$ to absorb the $\mathrm T_2$ dependence in the quadratic term\footnote{The factor of $\zeta$ in the rescaling is to normalise the Green's function since the fermions are Majorana. }. The resulting quartic Lagrangian are \rf{514},\rf{515}.

 \section{ Green's function}
\la{app:D}
In this section, we assume $k>2$. 
The eigenfunctions of the Laplace operator are Wigner function \cite{Lachieze-Rey:2005nyz} $D_{\m\m'}^j$ with $\ell=2j$.
For the $S^3/\mathbb Z_k$, the replacement $s\to s/k$  implies
\def\D{\mathrm D}
\be
\D_{\m \m^{\prime}}^j=e^{-i (\m-\m') \varphi} d_{\m \m^{\prime}}^j(\theta) e^{2i \m^{\prime}s/k},\qquad \int_{S^3/\mathbb Z_k }\D_{\m \m^{\prime}}^j(\xi)\,\bar \D_{\n\n^{\prime}}^i(\xi)
=\frac{2\pi^2}{k(2j+1)}\delta_{ij}\delta_{\m\n}\delta_{\m'\n'}\ .\la{51}
\ee
The eigenvalues of the Laplace operator remain the same as  $S^3$; these are
\be
-\nabla^2\D^j_{\m\m'}={4j(j+1)}{ }\D^j_{\m\m'}=\ell(\ell+2)D^j_{\m\m'}\ , \qquad \e_3 \D^j_{\m\m'}=-i\lambda \D^j_{\m\m'}\ ,\qquad \lambda =2\m'\ ,\quad n\in \mathbb Z\ ,
\ee
but with the periodicity condition under the quotient identifies $ 2\m'=kn$ for the AdS$_4$ scalars $X^a$ and $2\m'=kn+1$ for $z^\mu$. The shift by $1$ for $z^\mu$ comes from the normal bundle transformation under the quotient in $S^7/\mathbb Z_k$\footnote{The quotient identification for $z^\mu$ is $ z^\mu(s)\sim e^{2\pi i /k}z^\mu(s+2\pi)$ following from the $S^7/\mathbb Z_k$ identification $(Z_1,Z_2,Z_3,Z_4)\sim e ^{2\pi i /k} (Z_1,Z_2,Z_3,Z_4)$ for the target space fields, plus the world-volume identification of $s\to s+2\pi$.  }.
We are restricting a subset of eigenvalues allowed by the quotient. 
The normalised eigen-modes are 
\def \U{\mathrm U}
\be
\big|\U_{j\m\m'}\big|^2=\frac{k(2j+1)}{2\pi^2}\big|\D_{\m \m^{\prime}}^j\big|^2\ ,\qquad \int_{S^3/\mathbb Z_k }\U_{\m \m^{\prime}}^j(\xi)\,\bar \U_{\n\n^{\prime}}^i(\xi)
=\delta_{ij}\delta_{\m\n}\delta_{\m'\n'}\ .
\ee
which satisfy the following identity at fixed $j,m'$ 
\be
\sum_{\m=-j}^j \U_{j\m\m'}(\xi)\bar\U_{j\m\m'}(\xi)=\frac{2j+1}{V}\ ,\qquad V=\frac {2\pi^2}k\ .\la{d4}
\ee
The coincident propagators are written as follows:
\al{&
\left\langle X^i X^j\right\rangle_0=\delta^{ij} G_X\ ,\qquad\left\langle z^\mu \bar{z}_\nu\right\rangle_0=\delta^\mu{ }_\nu G_z\ , \qquad\left\langle z^\mu z^\nu\right\rangle_0=0 \ ,
}
where $G_{\alpha}=\{G_X,G_z\}$ can be written as 
\al{& 
G_{\alpha}=\sum_{j,\m,\m'}\frac{\U_{j\m\m'}(\xi)\bar \U_{j\m\m'}(\xi)}{2j(2j+2)+M^2_\alpha}=\sum_{n\in \mathbb Z}\sum_{\substack{\ell \geqslant|\lambda  | \\ \ell \equiv \lambda  \bmod 2}}\frac{\ell+1}{V\big(\ell(\ell+2)+M^2_\alpha\big)}=\sum_{n\in \mathbb Z}G^\alpha_{\lambda}\ ,\qquad \la{e66}\\
&  \alpha=\{X,z\}\ ,\qquad \lambda=kn+\zeta_\alpha\ , \qquad \zeta_X=0\ ,\qquad \zeta_Z=1\ .\la{e6}
}
In equation \rf{e66} we summed over $m$ using identity \rf{d4} and set
$\ell=2j$ and $\lambda=2m'$. The $\mathbb Z_k$ projection and the
charge of the fluctuation field restrict the second magnetic quantum
number to
\be
2m'=\lambda_\alpha=kn+\zeta_\alpha,\qquad n\in\mathbb Z,
\qquad \zeta_X=0,\quad \zeta_z=1.\la{d8}
\ee
Since $-j\leq m'\leq j$ and $j-m'\in\mathbb Z$, the allowed values
satisfy $\ell\geq|\lambda_\alpha|$ and
$\ell\equiv\lambda_\alpha\pmod 2$. The restriction in \rf{d8} projects out some of the $S^3$ modes when $k>2$.

The one-derivative propagators are (here $m$ labels the worldvolume coordinates and should not be confused with $\m$):
\al{&
\left\langle \e_{ a} X^i X^j\right\rangle_0=-i\delta^{ij} \delta_{a3}G_{X,3}=0\ ,\qquad G_{X,3}=\sum_{n\in \mathbb Z}nk\,G^X_{kn} \ ,\\
&\langle(\nabla_a z^\mu)\bar z_\nu\rangle_0=-\langle z^\mu(\nabla_a\bar z_\nu)\rangle_0
=-i\delta^\mu{}_\nu\delta_{a3}G_{z,3}\ ,\qquad G_{z,3}=\sum_{n\in \mathbb Z}(nk+1)\,G^z_{kn+1}\ .
}
where the $-i\,nk$ factor comes from the derivative $\e_3=-k\partial_s$ acting on the Wigner function in \rf{51}. We also used the definition $\nabla_i X^a\nabla_i X^b=\e_i  X^a \e_iX^b=g^{mn}\partial_mX^a \partial_n X^b$ and  $\nabla_i z^\mu\nabla_i  \bar z_\mu=g^{mn}D_m z^\mu D_n \bar z_\mu$ as in appendix \ref{s:wv}.
The coincident values of the two derivative propagators follow from the algebra of the frame on
the unit $S^3=SU(2)$. The operators
\be
J_a\equiv-\frac1{2i}\,e_a\ ,\qquad [J_a,J_b]=i\epsilon_{abc}J_c\ ,\qquad
J_\pm\equiv J_1\pm iJ_2=-\frac1{2i}\big(e_1\pm ie_2\big)\ . 
\ee
 On the Wigner functions they act on the second index:
$J^2\to j(j+1)$, $e_3=-2iJ_3\to -i\lambda$ with $\lambda=2\m'$, and $J_\pm$ are raising and lowering
operators. 
$J_\pm$ shift the Hopf weight  $\lambda$ by $\pm2$:
\be
J_\pm\,\D^j_{\m\m'}=\sqrt{j(j+1)-\m'(\m'\pm1)}\;\D^j_{\m,\m'\pm1}\ .
\ee
We then apply $J_\pm$ to the propagator \rf{e6}, finding that the action of $(e_1,e_1)=(e_2,e_2)$, while the off-diagonal terms vanish. 
The two derivative propagators are 
\al{&
\left\langle \nabla_{ a} X^i \nabla_bX^j\right\rangle_0=\delta^{ij}\left(S_X\right)_{ab}\ ,\qquad \left\langle \nabla_a z^\mu \nabla_b \bar{z}_\nu\right\rangle_0=\delta^\mu{ }_\nu\big[\left(S_z\right)_{ab}-i G_{z,3} \epsilon_{ab 3}\big]\ ,
}
where $S_\alpha$ is 
\al{
&S_\alpha=\text{diag}(P_\alpha,P_\alpha,G_{\alpha,33})\ ,\qquad
 P_\alpha=\sum_{n\in \mathbb Z}\sum_{\substack{\ell \geqslant|\lambda | \\ \ell \equiv \lambda \bmod 2}}
  \frac{(\ell+1)\left[\ell(\ell+2)-\lambda^2\right]}{2V\big(\ell(\ell+2)+\mathrm{M}_\alpha^2\big)}
\ ,\qquad G_{\alpha,33}=\sum_{n\in \mathbb Z}\lambda ^2\,G^\alpha_\lambda\ .
}
We also define 
\be
T_\alpha =\tr (S^\alpha)=2P_\alpha+G_{\alpha,33}\ ,\qquad U_\alpha =\tr[ (S^\alpha)^2]\ .\la{e512}
\ee
The equation of motion combination 
\al{&
E_X=\left[\mathcal{O}_X G_X\right]=0\ , \qquad E_z=\left[\mathcal{O}_z G_z\right]=0\ ,\la{dd16} \\
&\mathcal{O}_{X, z}=-\nabla_{X,z}^2+M_{X,z}^2\ , \qquad M_X^2=\frac{4\varkappa}{(1+\varkappa)^2}\ ,
 \quad M_z^2=\frac{\kappa(\kappa+2)-3}{(1+\kappa)^2}\  .\la{d17}
}
where we used the regularisation  $\delta(0)=0$. This implies the relation 
\be
E_\alpha=T_\alpha+M^2_\alpha G_\alpha=0\ .\la{e515}
\ee
 The bosonic quartic vertex with no derivatives are 
\be
\langle (X^2)^2\rangle =24 G^2_X\ , \qquad \langle X^2(z^\mu \bar z_\mu )\rangle =8G_X G_z\ ,\qquad \langle(z^\mu \bar z_\mu )^2\rangle =6G_z^2\ .\la{f1}
\ee
The bosonic two-derivative vertices give the following Wick contractions\footnote{$T_\alpha, U_\alpha$ are introduced in \rf{55}.}
\al{&
\langle X^2 \mathcal X\rangle =16G_X T_X\ ,\qquad \langle  (z^\mu \bar z_\mu )\mathcal X\rangle =8G_z T_X\ ,\qquad 
\\
&\langle  (z^\mu \bar z_\mu )\mathcal Z\rangle =4G_z T_z+2G_{z,3}^2\ ,\qquad \langle  \J_m \J^m \rangle =4G_z T_z-4G_{z,3}^2\ .
}The bosonic  four-derivative vertex are contracted to find 
\al{
&
\langle \mathcal X^2\rangle=16 T^2_X+8U_X\ ,\qquad \langle \mathcal X_{ab} X_{ab}\rangle=4T_X^2+20U_X\ ,\\
&
\langle \mathcal Z^2\rangle=4 T^2_z+2U_z+4G_{z,3}^2\ , \qquad \langle \mathcal Z_{ab}\mathcal Z_{ab}\rangle=T_z^2+5U_z-2G_{z,3}^2\ ,\\
&
\langle \mathcal X\mathcal Z\rangle=8T_X T_z\ ,\qquad \langle \mathcal X_{ab}\mathcal Z_{ab}\rangle=8\tr(S^X S^z)\ .\la{f6}
}

\section{Fermionic Green's function}
\la{app:E}
For the mass-deformed background, the fermionic Green's function follows a construction similar to that of the undeformed case in \cite{Tseytlin:2026dhy}. We highlight the modifications introduced by the mass deformation in this appendix.
 The fermionic Green's function is
\be
G_\theta(x,y)=\langle\theta(x) \bar\theta(y)\rangle=\not \!\!\mathscr D^{-1}=-i\,\mathscr D^{-1}\ ,\qquad \mathscr  D\equiv -i \not \!\!\mathscr D\ ,
\qquad \not \!\!\mathscr D\equiv\Gamma^a\mathscr D_a\ ,
\la{h1}
\ee
  In terms of the frame
$e_a$ of appendix \ref{s:wv}, and writing $\rho_a\equiv\Gamma_a$ for the tangent gamma matrices, which satisfy
$\rho_a\rho_b=\delta_{ab}+i\eps_{abc}\rho_c$ on the gauge-fixed spinor,
\be
\mathscr D_a\vartheta_S=\big(e_a-i\alpha_S\,\rho_a\big)\vartheta_S\ .
\la{h1b}
\ee
The operator $\mathscr  D$ commutes with four projection operators $P_{C,N}, \mathcal T_{C,N}$; thus can be reduced to a
family of $2\times2$ matrices.
$P_{C,N}$ splits the internal index into two four-dimensional blocks
\be
\mathscr D=-2\,\rho\cdot J-3\alpha_S\ ,\qquad
\alpha_C=\tfrac12-\tilde c\ ,\qquad \alpha_N=\tfrac12+\tilde c\ ,\qquad \tilde c=-ic=\tfrac{3-\vk}{6\,\qq}\ .
\la{h2}
\ee
where  $\rho^a\rho_a=3$ and $\rho^ae_a=-2i\,\rho\cdot J$. The $\mathcal T_{C,N}$ projectors further split the fermion into $\vartheta_{C,\pm},\vartheta_{N,\pm}$ components.  The weight $\lambda$ for fermions pick up a spin contribution: $\lambda=2m'+\kappa$
and quotient identification requires the following
\be
\lambda=kn+\kappa \ ,\qquad n\in\mathbb Z\ ,
\ee
where $\kappa$ is the Hopf charge: $\kappa=\pm1$ for $\vartheta_{C,\pm}$. This is the fermionic counterpart of $\lambda=kn$ for $X^r$ and $\lambda=kn+1$ for $z^\mu$ in \rf{e6}.  Following the same analysis as in \cite{Tseytlin:2026dhy}, we can write
\be
\rho\cdot J=-\tfrac12+\tfrac\lambda2\,\rho_3+\tfrac\tau2\,\rho_1\ ,\qquad \tau=\sqrt{d^2-\lambda^2}\ ,\qquad d\equiv 2j+1\ .
\ee
The Dirac operator becomes
\be
\mathscr D\ \to\ H_{\lambda,j}=\mu_S-\lambda\rho_3-\tau\rho_1\ ,\qquad \mu_S=1-3\alpha_S\ ,
\la{h5}
\ee
where in our mass deformed case $\mu_S$ depend on deformation parameter $\vk$ through $\alpha_S$ in \rf{h2}.
We also write down the fibre component of the operator
\be
-i\rho_3\mathscr D_3=-2\rho_3J_3-\alpha_S\ \to\ \nu_S-\lambda\rho_3\ ,\qquad \nu_S=1-\alpha_S\ .
\la{h6}
\ee
The constants are
\be
\mu_C=-\tfrac 12 +3\tilde c\ ,\qquad \mu_N=-\tfrac 12-3\tilde c\ ,\qquad \nu_C=\tfrac 12 +\tilde c \ ,\qquad \nu_N=\tfrac 12-\tilde c\ .
\ee
For $\vk\to 0$ one has $\tilde c=\frac12$, recovering the undeformed case. The eigenvalues of the inverse of the Dirac operator is then
\be
H_{\lambda,j}^{-1}=\frac{\mu_S+\lambda\rho_3+\tau\rho_1}{\mu_S^2-d^2}\ ,\qquad
\mu_S^2-d^2=-\big[\ell(\ell+2)+M_S^2\big]\ ,\qquad M_S^2\equiv1-\mu_S^2\ ,\qquad \ell\equiv d-1\ .
\la{h9}
\ee
The denominator is minus the eigenvalue of a scalar operator $-\nabla^2+M_S^2$ at level $\ell$
\be
M_C^2=1-\tfrac{(1-\vk)^2}{\qq^2}=\tfrac{4\vk}{\qq^2}=M_X^2\ ,\qquad
M_N^2=1-\tfrac4{\qq^2}=\tfrac{(\vk+3)(\vk-1)}{\qq^2}=M_z^2\ .
\la{h10}
\ee
The charged fermions therefore have the mass of the uncharged scalars $X^r$. The neutral fermions have the mass of the charged
scalars $z^\mu$. This is the pairing found in the one-loop determinant, now at the level of the
operator.

A zero mode requires $\mu_S=\pm d$ with $d$ a positive integer. In the undeformed theory $\mu_C=1$
and $\mu_N=-2$, which allows zero modes. For  $\vk\in(0,1)$, we have
$\mu_C\in(0,1)$, $\mu_N\in(-2,-1)$ and
\be
\mu_C-1=-\frac{2\vk}{\qq}\ ,\qquad \mu_N+2=+\frac{2\vk}{\qq}\ .
\la{h11}
\ee
The zero modes are lifted with non-zero $\vk$. The operator $\mathscr D$ is invertible and no projection is needed.

 The contribution of the block to the coincident Green's function is
\be
\big[G_\theta\big]_{\lambda,j}=-\frac{id}{V}\,\frac{\mu_S+\lambda\rho_3}{\mu_S^2-d^2}\ .
\la{h11b}
\ee
We note that the Green's function contains a pole at $\vk=0$, corresponding to the zero modes.
Similar to the bosonic case in \rf{e66}, the non-coincident Green's function still has sum over $\m$ of $\U_{j\m\m'}$ dependence.
For the  derivative $G_{\theta,3}=[\mathscr D_3G_\theta]$ we use \rf{h6},
\be
\big[\rho_3G_{\theta,3}\big]_{\lambda,j}=\frac dV\,\frac{(\nu_S-\lambda\rho_3)(\mu_S+\lambda\rho_3)}{\mu_S^2-d^2}\ .
\la{h12}
\ee
The fermionic Green's function at fixed weight $\lambda$ can then be further rewritten in terms of scalar function
\be
G^{\lambda'}(M^2)\equiv\frac1V\sum_{\substack{\ell\ge|\lambda'|\\ \ell\equiv\lambda'\,(2)}}\frac{\ell+1}{\ell(\ell+2)+M^2}
=\frac1{4V}\Big[L-\psi\Big(\tfrac{|\lambda'|}2+\tfrac{1-\nu}2\Big)-\psi\Big(\tfrac{|\lambda'|}2+\tfrac{1+\nu}2\Big)\Big]
\ ,
\qquad \nu=\sqrt{1-M^2}\ ,
\la{h13}
\ee
and projections  $P_{\uparrow,\downarrow}=\frac12(1\pm\rho_3)$. Note that $\nu=|\mu_S|$, so that   $\nu_X=\frac{1-\vk}{1+\vk}$ and $\nu_z=\frac2{1+\vk}$ respectively. These are
\be
\begin{aligned}
\big[G_\theta\big]_\lambda&=i\Big[(\mu_S+\lambda)\,G^{\lambda-1}\,P_\uparrow+(\mu_S-\lambda)\,G^{\lambda+1}\,P_\downarrow\Big]\ ,\\
\big[\rho_3G_{\theta,3}\big]_\lambda&=-\Big[(\nu_S-\lambda)(\mu_S+\lambda)\,G^{\lambda-1}\,P_\uparrow
+(\nu_S+\lambda)(\mu_S-\lambda)\,G^{\lambda+1}\,P_\downarrow\Big]\ .
\end{aligned}
\la{h14}
\ee
It remains to sum over the weights. We define the moments
\al{&
\cG^{(c)}_p(M^2)\equiv\sum_{n\in\mathbb Z}(kn+c)^p\,G^{kn+c}(M^2)\ ,\qquad p=0,1,2\ ,
\la{h15}
}
where the sum over $n$ is $\zeta$-regularised. These
are the coincident values of a scalar field of charge $c$ and of its fibre derivatives, taken along $e_3$.  The bosonic data of appendix~\xref{app:D} are
\al{&
G_X=\cG^{(0)}_0\ ,\quad G_{X,33}=\cG^{(0)}_2\ ,\quad \cG^{(0)}_1=0\ ,\qquad
G_z=\cG^{(1)}_0\ ,\quad H_z\equiv G_{z,3}=\cG^{(1)}_1\ ,\quad G_{z,33}=\cG^{(1)}_2\ ,\\
&G^{(2)}_{X}=\cG^{(2)}_{0}(M_X^2)\ , \qquad G^{(2)}_{X,3}=\cG^{(2)}_{1}(M_X^2)\ , \qquad G^{(2)}_{X,33}=\cG^{(2)}_{2}(M_X^2)\ .
}
The coincident Green's function and its fibre derivative are
\be
G_\theta=-i\big(s_CP_C+s_NP_N+v_C\,T_C\big)\ ,\qquad
\rho_3G_{\theta,3}=p_CP_C+p_NP_N+q_C\,T_C\ ,\qquad T_C\equiv\rho_3\cT_C\ ,
\la{h18}
\ee written in terms of bosonic Green's functions
\be
\begin{aligned}
s_C&=-\tfrac12\Big[(\mu_C+1)\big(G_X+G^{(2)}_X\big)-G^{(2)}_{X,3}\Big]\ ,\qquad
v_C=-\tfrac12\Big[(\mu_C+1)\big(G_X-G^{(2)}_X\big)+G^{(2)}_{X,3}\Big]\ ,\\
p_C&=-\tfrac12\Big[(\nu_C-1)(\mu_C+1)\big(G_X+G^{(2)}_X\big)+(\mu_C-\nu_C+2)\,G^{(2)}_{X,3}
-G_{X,33}-G^{(2)}_{X,33}\Big]\ ,\\
q_C&=-\tfrac12\Big[(\nu_C-1)(\mu_C+1)\big(G_X-G^{(2)}_X\big)-(\mu_C-\nu_C+2)\,G^{(2)}_{X,3}
-G_{X,33}+G^{(2)}_{X,33}\Big]\ ,\\
s_N&=-(\mu_N+1)\,G_z+H_z\ ,\qquad
p_N=-(\nu_N-1)(\mu_N+1)\,G_z-(\mu_N-\nu_N+2)\,H_z+G_{z,33}\ ,\\
v_N&=q_N=0\ .
\end{aligned}
\la{h19}
\ee
The remaining first-derivative functions follow from the equation of motion
\be
E_\theta\equiv\rho^aG_{\theta,a}=0\ ,\qquad G_{\theta,3}=\rho_3X\ ,\qquad G_{\theta,\hat m}=-\tfrac12\,\rho_{\hat m} X\ ,\qquad
X\equiv p_CP_C+p_NP_N+q_CT_C\ .
\la{f20}
\ee
The function $\mathcal S_{ab}=[\langle \mathscr D_a\theta\,\overline{\mathscr D_b\theta}\rangle]$ appear through its
antisymmetric part. With $\mathscr D_a=e_a+\Omega_a$, $\Omega_a=-i\alpha_S\rho_a$,
\be
\mathcal S_{ab}-\mathcal S_{ba}=2\eps_{abc}G_{\theta,c}+R_{ab}\,G_\theta+[\Omega_b,G_{\theta,a}]-[\Omega_a,G_{\theta,b}]\ ,\quad
R_{ab}=\frac{4i}{3}\,\varrho\,\eps_{abc}\rho_c\ ,\quad \varrho\equiv\frac{\vk(\vk+3)}{3\,\qq^2}\ .
\la{f21}
\ee
The curvature is the same in both sectors, since
$\alpha_C(1-\alpha_C)=\alpha_N(1-\alpha_N)=\frac14-\tilde c^2=\frac23\varrho$.

The charge-two $G^{(2)}_\alpha$ in \rf{h19} can be written in terms of $G_\alpha$
\be
G^{kn+2}(M_X^2)=G^{kn}(M_X^2)-\frac1V\,\frac{\lambda_n}{\lambda_n^2-\nu_X^2}\ ,\qquad
G^{\lambda_n}(M_z^2)=G^{kn}(M_X^2)-\frac1{2V}\,\frac1{\lambda_n+\nu_X}\ ,
\la{h22}
\ee
where $\lambda_n=kn+1$.
The  fermionic data are expressed through the bosonic ones:
\al{
s_C&=G_{z,3}-\frac2\qq\,G_X\ ,\qquad s_N=G_{z,3}+\frac{1-\vk}{\qq}\,G_z\ ,\qquad v_C=-G_{z,3}\ ,\qquad q_C=-\frac{4\vk}{3\,\qq}\,G_{z,3}\ ,\\
p_C&=G_{X,33}+\frac{M_X^2}{3}\,G_X+\frac{4\vk}{3\,\qq}\,G_{z,3}\ ,\qquad
p_N=G_{z,33}+\frac{M_z^2}{3}\,G_z-\frac{4\vk}{3\,\qq}\,G_{z,3}\ .
}
This is the final form of the coincident fermionic Green's functions.
Let us further introduce the notation $S_{\circ\circ}=G_\theta$ and $S_{a\circ }=G_{\theta,a}$, the coincident propagators and Wick contraction properties
\al{&
\langle \bar \vartheta_S \mathcal M\, \vartheta_S\rangle =-\tr (\mathcal M\, G_\theta P_S)=-\tr (\mathcal M\, \mathcal S_{\circ \circ}P_S)\ ,\la{e25}
\quad\\
& \langle \bar \vartheta_S \mathcal M\,\mathscr D_a  \vartheta_S\rangle=-\tr (\mathcal M\, G_{\theta,a} P_S)=-\tr (\mathcal M\, \mathcal S_{a\circ } P_S)\ ,\\
&\langle \mathscr D_a\bar \vartheta_S\, \mathcal M\, \mathscr D_b\vartheta_S\rangle=-\tr(\mathcal M \, \mathcal S_{ba}\,P_S)\ ,\\
&\big\langle(\vt \mathcal M_1D_\mu\vt)(\vt \mathcal M_2D_\nu\vt)\big\rangle=
\tr(\mathcal M_1\mathcal S_{\mu\circ})\tr(\mathcal M_2\mathcal S_{\nu\circ})-\tr(\mathcal M_1\mathcal S_{\mu\circ}\mathcal M_2\mathcal S_{\nu\circ})-\tr(\mathcal M_1^cG_\theta \mathcal M_2\mathcal S_{\nu\mu})\ ,\la{e28}
}
where $\mathcal M_1, \mathcal M_2$ are arbitrary gamma matrices and $\mathcal M^c=C^{-1}\mathcal M^TC$.

\section{A candidate mixed-sector M2-brane family}
\label{app:F}

We take the worldvolume coordinates to be
$\xi^i=(\xi^1,\xi^2,\xi^3)$ and consider the embedding
\begin{equation}
 u=\xi^1,\qquad
 \phi_2=\phi_3=\frac{\xi^3}{2},\qquad
 \psi_2=-\psi_3=\frac{\xi^2}{2},
 \label{G1}
\end{equation}
with $0\leq\xi^1\leq\pi/2$ and the AdS$_4$ angular coordinates fixed.
The embedding extends between the two internal three-spheres, wrapping a
 great circle in each. The embedding extremizes the M2-action at 
 \be
 \rho=0\ ,\qquad \psi_1=-\phi_1 =\frac \pi 4 \ .
 \ee
 At $\rho=0$, define
\begin{equation}
 Y_1=1+\varkappa\cos^2\xi^1,\qquad
 Y_2=1-\varkappa\sin^2\xi^1,\qquad
 W=(Y_1Y_2)^{1/6}.
\end{equation}
The induced metric and its volume density are
\begin{align}
 ds_{\mathrm{M2}}^2
 &=R^2W^2\left[
     (d\xi^1)^2
    +\frac{\cos^2\xi^1}{Y_1}(d\xi^3)^2
    +\frac{\sin^2\xi^1}{Y_2}(d\xi^2)^2
   \right],
 \label{G2}\\
 \sqrt{\det g_{\mathrm{M2}}}
 &=R^3\sin\xi^1\cos\xi^1 .
 \label{f4}
\end{align}
The metric depends on the deformation, while its volume density does not.
At $\varkappa=0$ it is the round metric on the covering $S^3$; for
nonzero $\varkappa$ it is generally deformed.

The classical on-shell action at this saddle gives
\begin{equation}
 S_{\mathrm{cl}}^{\mathrm{mixed}}
 =\frac{2\pi^2}{k}R^3T_2
 =2\pi\sqrt{\frac{2N}{k}} .
\end{equation}
Using the leading saddle relation \rf{215},
the action becomes
\begin{equation}
 S_{\mathrm{cl}}^{\mathrm{mixed}}
 =\frac{4\mu_*}{k(1-\varkappa^2)} .
\end{equation}
This agrees with the common exponential weight of the $(+,-)$ and $(-,+)$
terms in the mass-deformed grand potential. Matching the one-loop prefactor would provide a concrete check for this possible saddle.

The embedding in \rf{G1} is one representative of a continuous set of candidate M2 embeddings with the same on-shell action. The background symmetry allows the two chosen great circles to be rotated
within their respective three-spheres. 
The embedding can be written as 
\be
(Z^1,Z^2,Z^3,Z^4)=(\cos \xi^1\,e^{i\xi^3}v;\,\sin \xi^1\,e^{-i\xi^2}w)\ ,\qquad v v^\dagger=ww^\dagger=1\ ,
\ee
which produces the same induced metric as in \rf{G2}.
A shift in $v\to v e^{i\theta_1}$ or $w\to we^{i\theta_2}$ can be absorbed into the redefinition of the world-volume coordinates $\xi^2,\xi^3$. This consist of a family of embeddings labelled by
\begin{equation}
 ([v],[w])\in\mathbb{CP}^1\times\mathbb{CP}^1,
 \label{f9}
\end{equation}
appearing also  in the equivariant-localization analysis of \cite{BenettiGenolini:2026gjn}.
The representative \eqref{G1} is one member of this candidate family.
Its four real tangent directions are bosonic collective modes. 
Establishing the identification of the present embeddings with that family requires an explicit map of the coordinates and quotient actions, together with a check of the membrane $\kappa$-symmetry condition. The collective-coordinate measure and
one-loop determinant remain to be determined.

\bibliography{bib}
\bibliographystyle{JHEP}

\end{document}